\documentclass[a4paper,fleqn,12pt]{cas-sc}

\usepackage[numbers]{natbib}
\usepackage{xcolor}

\def\tsc#1{\csdef{#1}{\textsc{\lowercase{#1}}\xspace}}
\tsc{WGM}
\tsc{QE}
\tsc{EP}
\tsc{PMS}
\tsc{BEC}
\tsc{DE}

\begin{document}
\let\WriteBookmarks\relax
\def\floatpagepagefraction{1}
\def\textpagefraction{.001}
\shorttitle{Laminarization of heated compressible pipe flow}
\shortauthors{Kumar and Maeda}

\title[mode = title]{Numerical analysis of laminarization in heated turbulent pipe flow with finite compressibility effects}                      

\author[1]{Vedant Kumar}[orcid=0000-0001-8502-3639]
\cormark[1]
\ead{kumar998@purdue.edu}
\credit{Conceptualization, Methodology, Software, Validation, Formal analysis, Investigation, Data curation, Writing - Original Draft}

\affiliation[1]{organization={School of Aeronautics and Astronautics, Purdue University},
                city={West Lafayette},
                state={Indiana},
                postcode={47907},
                country={USA}}

\author[1]{Kazuki Maeda}[orcid=0000-0002-5729-6194]
\ead{kmaeda@purdue.edu}
\credit{Conceptualization, Methodology, Software, Formal analysis, Investigation, Resources, Data curation, Writing - Original Draft, Project administration, Funding acquisition}

\cortext[cor1]{Corresponding author}

\begin{abstract}
We study the heat-induced laminarization of spatially evolving gaseous turbulent pipe flow at a moderate subsonic bulk Mach number ($M_b$) using direct numerical simulation (DNS).
First, we use DNS and the standard $k-\omega$ SST Reynolds-averaged Navier--Stokes (RANS) model to simulate two pipe flows with constant wall heat flux addressed in the low-Mach experiments of Shehata and McEligot (1998), one undergoing weak laminarization (bulk inlet Reynolds number: $Re_b=6000$) and the other strong laminarization ($Re_b = 4300$), over 30 diameter length. The DNS shows favorable agreement with the measurements, while the RANS model suffers under-prediction of wall temperature, confirming the accuracy of and our need for DNS.
Second, we analyze the effect of compressibility on laminarization by increasing the inlet $M_b$ with $Re_b$ fixed at 4300. The higher inlet $M_b$ leads to stronger streamwise acceleration and faster decay of turbulent stresses.
Meanwhile, the skin friction coefficient increases and the mean streamwise velocity peak shifts radially from the center of the pipe towards the wall, in contrast to laminarized flows observed in the low-$M_b$ limit. Flow statistics and visualizations indicate a more pronounced weakening of fluctuations and coarsening of flow structures during the laminarization process at higher $M_b$.
\end{abstract}

\begin{keywords}
Direct numerical simulation \sep
Turbulent pipe flow \sep 
Flow laminarization \sep
Variable fluid properties \sep
Compressibility effects
\end{keywords}

\maketitle

\section{Introduction}
Convective heat transfer is crucial to the cooling of energy systems in various domains. Modern applications that require intensive cooling include high temperature/high-pressure aerospace propulsion systems, high power nuclear reactors, and the computing infrastructure in data centers. In these systems, coolant fluids circulate through pipes under turbulent flow conditions to achieve high heat transfer rates.
Gases such as helium are attractive working fluids since they remain chemically inert and safe even for environments at high temperatures, as used in high-temperature gas-cooled reactors (HTGRs)~\citep{HTGR_OECD}, 
such as Peach Bottom and Fort Saint Vrain~\citep{FortVrain_2004} in the United States, and the high-temperature engineering test reactor (HTTR)~\citep{HTTR_Japan} in Japan. 

Under strong heating conditions, the turbulent flow near the pipe walls (referred to as just ``wall'' hereafter) can undergo
partial ``laminarization'' (also referred to as ``relaminarization''), where the turbulent fluctuations and mixing become significantly weaker. This laminarization is attributed to streamwise flow acceleration and an increase in viscosity with temperature, which leads to a reduction in the bulk Reynolds number $Re_b$.
This in turn deteriorates heat transfer, thereby limiting cooling performance.
Early experiments ~\citep{McEligot_IJHMT_1970,Perkins_JHT_1975,Shehata_Report_1995,Shehata_IJHMT_1998}
have quantified the heat transfer degradation over a range of Reynolds numbers and wall heating rates. These observations have been successfully reproduced using high-fidelity direct numerical simulations (DNS)~\citep{Satake_IJHMT_2000,Bae_PoF_2006,Chu_IJHMT_2016},
and have provided additional insights into the decay of turbulence statistics with downstream evolution. More recently, further experiments at high temperature and high pressure conditions relevant to HTGRs were performed using heated graphite  channels~\citep{Valentin_JHT_2017,Valentin_JHT_2018_Lam,Valentin_JHT_2018_ForcedMixed}. Collectively, these studies have shown that strong heating
leads to significant reduction in $Re_b$ and wall Nusselt numbers $Nu_w$, as well as low Reynolds stresses despite the Reynolds number being significantly larger than the conventional range of laminar-turbulence transition.

Most of these studies have explored the parameter space of Reynolds number and heat flux. However, in long heated pipe sections or under intense heating, streamwise acceleration can lead to the increase of bulk Mach number $M_b$ above 0.3, where compressibility effects are non-negligible. Nevertheless, the effects of $M_b$ on heat-induced laminarization in internal flows have received relatively little attention.
Numerical simulations can provide critical insights into these flows without the need for large-scale experimental facilities. 
Predicting laminarization requires careful selection of the modeling approach in terms of its cost and accuracy. Reynolds-averaged Navier--Stokes simulations (RANS) are a popular approach because of their reasonable computing cost, yet they suffer a wide variability in predictions using different models because multiple effects
including streamwise acceleration and variable fluid properties are coupled ~\citep{Mikie_IJHMT_2002}.
DNS is desirable to achieve a high prediction accuracy with minimal modeling assumptions \citep{moin1998direct}, while its application to fully compressible flows over the time- and spatial scale associated with laminarization can become significantly more expensive than DNS of variable density flows. Meanwhile, with a careful implementation, it is now feasible within a reasonable simulation time using graphical processing unit (GPU) accelerators, without massive resources.
These considerations motivate the use of DNS to quantify the compressibility effects on the heat-induced laminarization of turbulent pipe flow.

The present study is twofold. First, we use DNS and the standard $k-\omega$ SST Reynolds-averaged Navier--Stokes (RANS) model to simulate two pipe flows with constant wall heat flux addressed in the low-Mach experiments of Shehata and McEligot (1998), one undergoing weak laminarization (bulk inlet Reynolds number: $Re_b=6000$) and the other strong laminarization ($Re_b = 4300$), over 30 diameter length. In these simulations, $M_b$ is maintained below 0.3 throughout the pipe to ensure low-Mach conditions.
The DNS is verified by comparing against reference data, in a region where turbulence is fully developed upstream of the heating section.
The results of the DNS and RANS are compared against the measurements in the heated section by examining the variations of the bulk temperature and $Re_b$ as well as the wall temperature and $Nu$, and those of the wall-normal profiles of streamwise velocity and temperature. These comparisons are intended not only to validate the DNS results but also to assess the necessity of using DNS to simulate laminarization, rather than using untuned RANS models.
Second, we analyze the effect of compressibility by performing two additional cases of DNS by increasing the inlet $M_b$ ($M_{b,in}$), one at 0.25 and the other at 0.3, with $Re_b$ fixed at 4300. In these cases, due to wall heating, $M_b$ increases toward downstream to exceed 0.3 and the compressibility effects become non-negligible.
The simulations show that the higher $M_b$ leads to greater mean-flow acceleration and pressure drop, and smaller increase in bulk temperature downstream. The streamwise acceleration enhances laminarization while increasing the skin friction coefficient. The streamwise variation of the wall-normal profiles of velocity and temperature are carefully examined on the wall coordinate by accounting for variable fluid properties to characterize two distinct laminarization pathways, one due to the increase of $M_b$ and the other due to the decrease of $Re_b$. At high $M_b$, the streamwise velocity peak shifts radially from the pipe center toward the wall. We attribute this shift to the strong favorable pressure gradient that acts as a pseudo-buoyancy force to accelerate the heated, lighter near-wall fluid downstream more strongly relative to the colder, denser fluid in the core. The variations in the Reynolds stress components, turbulent momentum and energy transfer, and kinetic energy production indicate that turbulence decay becomes more pronounced at higher $M_{b,in}$. The visualization of the instantaneous temperature and velocity fluctuations on pipe cross-sections and the Q-criterion isosurfaces along the pipe length show the more pronounced decay and coarsening of the flow structures.
Collectively, these results indicate that the downstream flow evolution is sensitive to the choice of $M_{b,\mathrm{in}}$, with gas compressibility enhancing turbulence degradation.

\section{Method}\label{secMethod}
\subsection{Formulation}
We perform DNS by solving the conservative form of the 3D compressible Navier--Stokes equations,
\begin{equation}\label{govEq}
\begin{aligned}
\dfrac{\partial \rho}{\partial t} + \dfrac{\partial(\rho u_i)}{\partial x_i} &= 0,\\
\dfrac{\partial(\rho u_i)}{\partial t} + \dfrac{\partial (\rho u_i u_j)}{\partial x_j} &= -\dfrac{\partial p}{\partial x_i} + \dfrac{\partial \tau_{ij}}{\partial x_j},\\
\dfrac{\partial (\rho E)}{\partial t} + \dfrac{\partial \left[\left(\rho E + p\right)u_i\right]}{\partial x_i} &= \dfrac{\partial (\tau_{ij} u_j)}{\partial x_i} + \dfrac{\partial}{\partial x_i}\left(\kappa\dfrac{\partial T}{\partial x_i}\right),
\end{aligned}
\end{equation}
where $\rho$ is density, $u_i$ are the velocity components, $p$ is pressure, $T$ is temperature, $\kappa$ is thermal conductivity,
and $E = C_v T + 0.5 u_k u_k$ is the total energy per unit mass. The terms follow the standard index notation where repeated indices imply
summation. Considering Newtonian fluids, the viscous stress tensor is written as
\begin{equation}
  \tau_{ij} = 2 \mu \left( S_{ij} - \dfrac{1}{3} \dfrac{\partial u_k}{\partial x_k} \delta_{ij}\right), \quad 
  S_{ij} = \dfrac{1}{2}\left(\dfrac{\partial u_i}{\partial x_j} + \dfrac{\partial u_j}{\partial x_i}\right),
\end{equation}
where $\mu$ is the dynamic viscosity. The fluid is a calorically-perfect ideal gas with constant specific heats at constant pressure and volume ($C_\mathrm{p},C_\mathrm{v}$) and $\gamma = C_\mathrm{p}/C_\mathrm{v}=1.4$ to model air.
Both $\mu$ and $\kappa$ vary as power laws of temperature with fixed exponent $n=2/3$, resulting in a constant Prandtl number $Pr = 0.71$.
The conservation equations are solved in a Cartesian frame with $x_i = (x,y,z)$ and $u_i = (u_x,u_y,u_z)$, where $z$ is along the pipe axis.
Cylindrical coordinates $(r,\theta,z)$ along the radial, azimuthal, and axial directions, respectively, are used for describing the
geometry and for computing flow statistics. Here, $\langle\cdot\rangle_\theta$ and $\langle\cdot\rangle_t$ denote azimuthal and time averages,
respectively, and $\overline{\psi} = \langle \langle \psi \rangle_\theta \rangle_t$ for any flow variable $\psi$.

\begin{figure}[pos=htbp]
	\centering
	\includegraphics[width=.9\columnwidth]{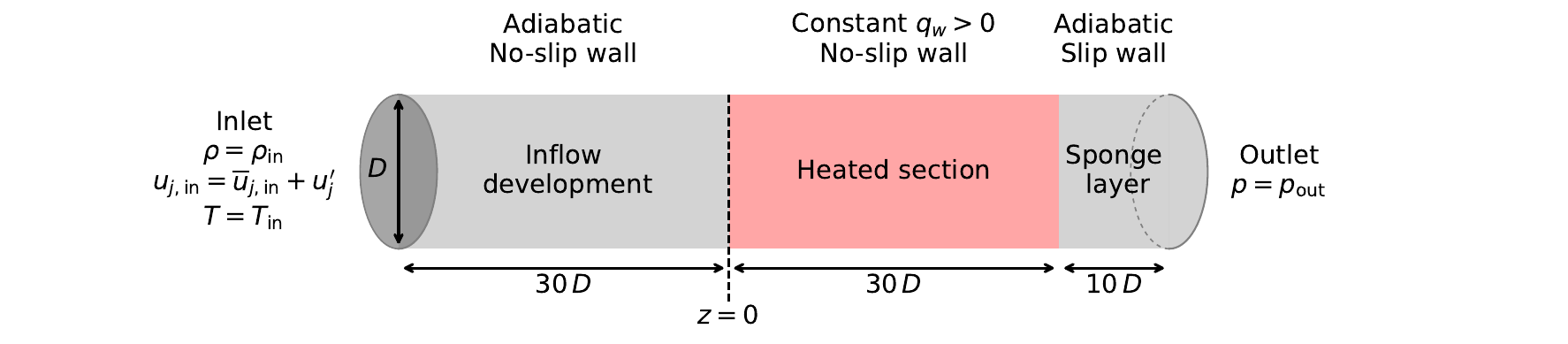}
	\caption{Schematic representation of the problem setup.}
	\label{figSchematic}
\end{figure}

The problem setup and boundary conditions for the current study are sketched in Fig.~\ref{figSchematic}.
The pipe is $70D$ long, where $D$ is the uniform diameter of the pipe, with a smooth wall. At the inlet (left face, represented using subscript `in'), we prescribe density $\rho_\mathrm{in}$, temperature $T_\mathrm{in}$,
and a mean streamwise velocity profile $\overline{u}_z(r)$ whereas $\overline{u}_r(r)=\overline{u}_\theta(r) = 0$. To accelerate transition to
turbulence, we perturb the velocity components with artificial fluctuations generated using the digital filtering approach~\citep{Xie_FTC_2008}.
Both $\overline{u}_z(r)$ and the Reynolds stress tensor $\overline{u_i^\prime u_j^\prime}$ used for generating the artificial fluctuations at
the inlet are taken from the reference DNS data of \citet{Yao_JFM_2023} for turbulent pipe flow at $Re_\tau \approx 180$. The inflow development
section is $30D$ long to allow the development of artificial fluctuations into realistic turbulence, with the origin $z=0$ set at its
downstream end. Next, the heated section (region of interest) is also $30D$ long, following previous DNS studies \citep{Bae_PoF_2006,Chu_IJHMT_2016}
that also reproduce the experiments of \citet{Shehata_IJHMT_1998}. This is followed by a $10D$ long near-outlet sponge layer that damps the 
fluctuations before flow reaches the outlet (right face, represented using subscript `out') to minimize reflections
into the domain. This region is excluded from results discussed in the present study, and its mathematical formulation is given in Appendix~\ref{spongeLayerDef}.
At the outlet, we prescribe a constant static pressure $p_\mathrm{out}$ and extrapolate remaining variables. At the pipe wall, we impose no-slip boundary condition (except in the sponge layer) and a piece-wise constant wall heat flux 
$q_w = \kappa_w (\partial T/\partial r)|_w$ along the pipe length as
\begin{equation}
  q_w(z) =
  \begin{cases}
    0, & z < 0, \\
    q_{w,0}, & 0 \le z \le 30D, \\
    0, & z > 30D,
  \end{cases}
\end{equation}
with positive $q_w$ implying heat flux into the fluid and $q_{w,0}$ being constant. The wall is adiabatic in the inflow development section
so that the inflow fluctuations develop into equilibrium turbulence prior to the onset of heating. In the sponge layer, we use an adiabatic
slip wall to prevent wall friction and heating from modifying the flow as it relaxes towards the outlet (see Appendix~\ref{spongeLayerDef}).

\subsection{Numerical framework}
The governing equations are discretized and numerically integrated using a finite-volume scheme on unstructured hexahedral grids, within our in-house, GPU-accelerated framework. The framework is based on the miniapp \texttt{miniAero}~\citep{Franko_AIAACFD_2015,miniAeroPearson} under the Mantevo project~\citep{Heroux_Sandia_2009}, and
uses a combination of MPI and Kokkos \citep{Edwards_JPDC_2014} for inter- and intra-node parallelism. 
For the numerical integration, conserved flow quantities are collocated at the cell centers. The convective fluxes are computed using a total kinetic energy preserving central scheme of \citet{Modesti_CF_2017}.
For the viscous fluxes, we first compute the cell-center gradients using the Green-Gauss method, followed by evaluating the face gradients using the method by \citet{Haselbacher_AIAA_2000}.
We use an explicit strong-stability-preserving Runge-Kutta $3^\mathrm{rd}$-order
(SSP-RK3) scheme to evolve the state variables in time~\citep{Gottlieb_Shu_SSPRK3}.

\begin{figure}[pos=htbp]
	\centering
	\includegraphics[width=0.35\columnwidth]{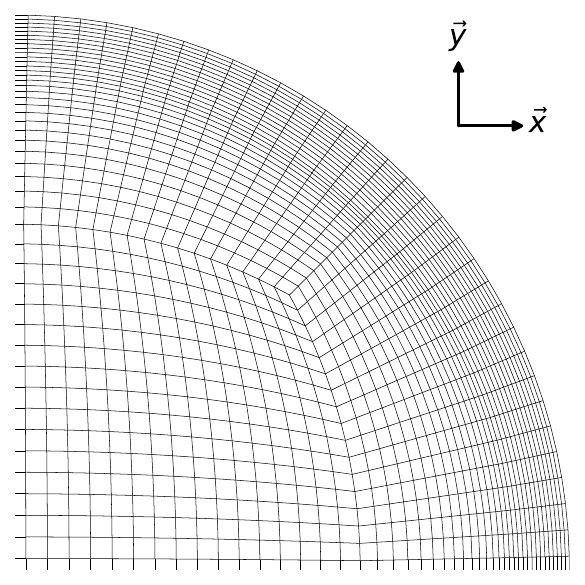}
	\caption{Wireframe representation of one quadrant of a two-dimensional slice of the pipe mesh
  used for case 445M015C (see Table~\ref{tableCases}). The mesh is symmetric about the horizontal and vertical axes.}
	\label{figGridSlice}
\end{figure}

The unstructured grid is generated using \texttt{Gmsh} \citep{Geuzaine_Gmsh_2009} with a geometry script based on the \texttt{PipeMesh} repository \citep{pipeMeshKTH}. 
For reference, a quadrant of the two-dimensional slice of the mesh used for case 445M015C (coarse mesh variant of 445M015 used for grid convergence test, see Section~\ref{subSecFlowPar} for case nomenclature) 
is shown in Fig.~\ref{figGridSlice}. This planar mesh is then extruded along the pipe axis with uniform grid spacing.
This butterfly topology resolves the near-wall turbulence with wall-orthogonal cells that gradually blend with a center square-like region to avoid cells with zero size at the pipe axis. 
The grid resolution (in plus units) towards the end of the inflow development section for different cases is listed in Table~\ref{tableCases}. Here, plus units are based on the viscous length
scale $\delta_\nu = \nu_w/u_\tau$, where $\nu_w$ is the kinematic viscosity at the wall and $u_\tau = \sqrt{\tau_w/\rho_w}$ is friction velocity defined using wall shear stress $\tau_w$ and
density at the wall $\rho_w$. The wall distance is $\eta = R-r$, with $R=D/2$ as the pipe radius. Then,
$\Delta \eta^+_w$ and $\Delta (R\theta)^+$ are the wall-normal and tangential grid resolutions at the wall, with $\Delta z^+$ as the streamwise grid spacing. The grid resolutions for the current cases are comparable to previous DNS studies
of turbulent pipe flow~\citep{Yao_JFM_2023,Pirozzoli_JFM_2021}. Since the friction Reynolds number $Re_\tau = u_\tau R/\nu_w$ decreases downstream with wall heating, the grid resolution in plus units becomes finer 
in the heated section. Still, the same physical grid spacing is retained for simplicity and the results are assessed for grid convergence below. 

\subsection{Flow parameters}\label{subSecFlowPar}
Our simulation cases are based on the experimental runs $445$ and $618$ from \citet{Shehata_IJHMT_1998}.
The three digits used for the nomenclature of these cases is based on the first digit of their respective bulk Reynolds number $Re_{b} = \rho_b U_b D/\mu_b$
($\approx 4300$ and $6000$, respectively) and the last two digits from the uniform non-dimensional wall heat flux 
$q_w^+ = q_{w,0}/(\rho_b U_b C_p T_b)$ ($= 0.0045$ and $0.0018$, respectively), both defined using bulk quantities (represented using subscript `b') at $z=0$.
Hence, the effects of turbulence laminarization are expected to be stronger
for run $445$ with its lower $Re_b$ and higher $q^+_w$. Here, the bulk velocity $U_b$ is computed from the mass flow rate,
bulk temperature $T_b$ from the mass-flux-weighted bulk enthalpy, and $\mu_b$ is evaluated at $T_b$.
For simplicity, we only consider pure forced-convection cases as previous DNS studies \citep{Bae_PoF_2006,Chu_IJHMT_2016} have shown that buoyancy effects are 
limited even for the strongly-heated run $445$. Following these same studies, we set the length of the heated section as $30D$ instead of $\approx 25D$ in 
\citet{Shehata_IJHMT_1998}, and we increase the heat flux for run 445 to $q_w^+ = 0.0047$ ($\approx 5\%$ larger than the nominal value) since it has been shown to 
improve the match with the experimental data. 

The flow is characterized by the non-dimensional parameters, $Re_b$, $Pr$, $q_w^+$, bulk Mach number $M_b = U_b/a_b$, and the Eckert number $Ec = U_b^2/(C_p (T_w - T_b))$,
where $a_b = \sqrt{\gamma R T_b}$ is the speed of sound based on bulk temperature and $R$ is the gas constant.
Previous DNS studies~\citep{Bae_PoF_2006,Chu_IJHMT_2016} considered the low-Mach limit, where $Ec$ is negligible, and only varied $Re_b$ and $q_w^+$
with only minor variations in $Pr$. In the present study, we keep $Pr=0.71$ fixed and additionally vary $M_b$. For validation against the experiments,
we consider low-Mach cases 618M015 and 445M015, where the last three digits denote the bulk Mach number at the inlet
$M_{b,\mathrm{in}} = 0.15$. To assess compressibility effects, we consider two additional cases for run 445 with
$M_{b,\mathrm{in}} = 0.25$ and $0.30$ (cases 445M025 and 445M030), as listed in Table~\ref{tableCases}.
Finally, $Ec \sim \mathcal{O}(1e-2)$ for all cases, except 445M030 where it increases to $Ec \approx 0.165$ towards the end
of the heated section due to flow acceleration. Nevertheless, we consider that the effects of variations in $Ec$ are small compared to those of $M_b$.

\begin{table}[width=.9\linewidth,cols=4,pos=h]
\caption{Description of simulation cases.}\label{tableCases}
\begin{tabular*}{\tblwidth}{@{}LCCCCCC@{} }
\toprule
Case & $Re_{b}$ & $q_w^+$ & $M_{b,\mathrm{in}}$ & $\Delta \eta^+_w$ & $\Delta(R\theta)^+$ & $\Delta z^+$\\
\midrule
618M015 & 6000 & 0.0018 & 0.15 & 0.83 & 6.2 & 10.0\\
445M015C & 4300 & 0.0047 & 0.15 & 1.03 & 7.7 & 12.3\\
445M015 & 4300 & 0.0047 & 0.15 & 0.83 & 6.2 & 9.9\\
445M025 & 4300 & 0.0047 & 0.25 & 0.81 & 6.1 & 9.7\\
445M030 & 4300 & 0.0047 & 0.30 & 0.81 & 6.1 & 9.7\\
\bottomrule
\end{tabular*}
\end{table}

\subsection{Reynolds-averaged Navier--Stokes simulations}
The engineering design of such heat transfer systems largely relies on Reynolds-averaged Navier--Stokes (RANS) simulations due to their cheaper cost than DNS, albeit at the expense of accuracy. To quantify the accuracy of RANS relative to DNS in predicting heat-induced laminarization in the low-Mach regime, we perform RANS simulations of runs 445 and 618 using ANSYS Fluent (2024 R1) using the standard two-equation $k-\omega$ SST model~\citep{Menter_RANS}. Flow compressibility effects are neglected in the RANS simulations ($M_b = \mathcal{O}(10^{-3})$). The same grid topology is used as the DNS (as shown in Fig.~\ref{figGridSlice}) with grid resolutions $\Delta r^+_w \approx 0.8$, $\Delta z^+ \approx 50$, and $\Delta (R\theta)^+ \approx 25$ for both cases.

\section{Results}\label{secResults}
We now present the results. First, we present verification of the modeled turbulence in the adiabatic section. Then, we will validate the solutions in the heated section for the low-Mach cases 445M015 and 618M015 by comparing with the experimental data of \citet{Shehata_IJHMT_1998}. This will be followed by a discussion on effects of compressibility on heat-induced laminarization on run 445 by including the higher Mach number cases (445M025 and 445M030).

\subsection{Solution verification}\label{subSecSolVerification}
We verify that the turbulent flow becomes fully developed in the adiabatic section before reaching the heated section ($z/D \geq 0$) and that the results are grid converged. To this end, we compute flow quantities spatially averaged along the azimuthal direction and temporally averaged over 10 flow-through times, after the first 5 flow-through times as to exclude the initial transient period, and then compare the results against the reference DNS data of \citet{Pirozzoli_JFM_2021}.

\begin{figure}[pos=htbp]
  \centering
  \begin{minipage}{0.48\columnwidth}
    \centering
    \includegraphics[width=\columnwidth]{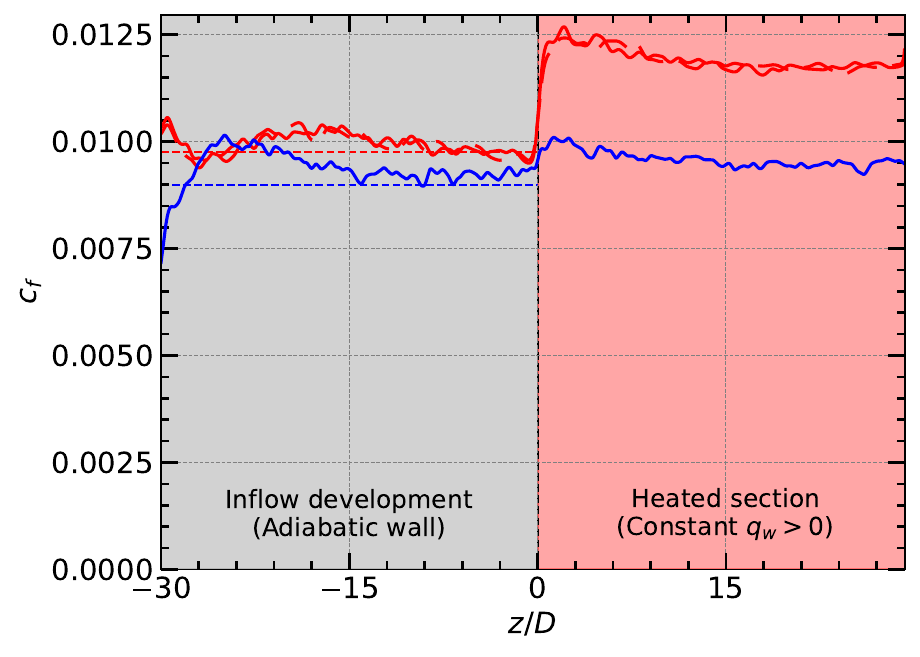}
  \end{minipage}\hfill
  \begin{minipage}{0.48\columnwidth}
    \centering
    \includegraphics[width=0.95\columnwidth]{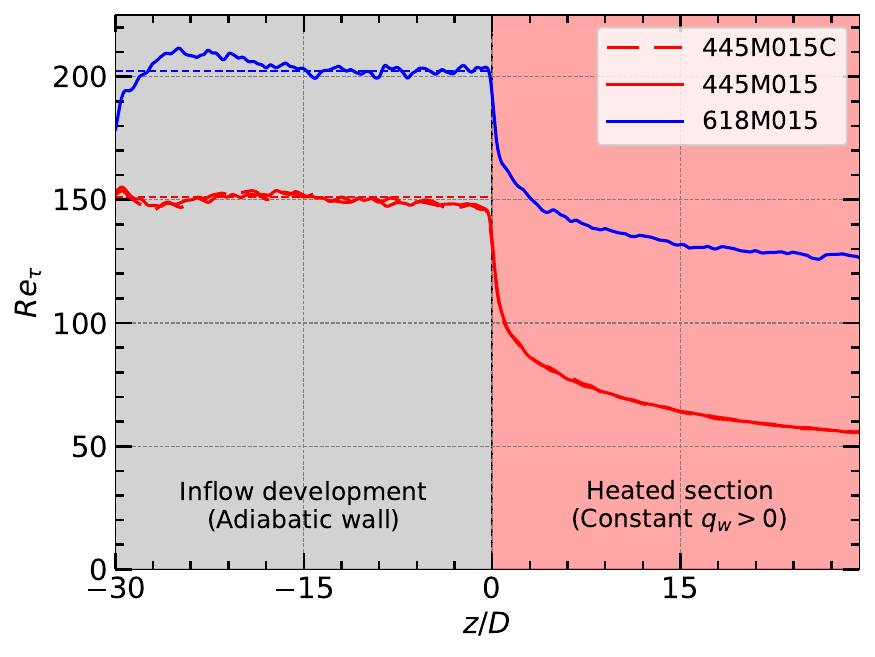}
  \end{minipage}
  \caption{Downstream evolution of the skin friction coefficient $c_f$ (left)
  and friction Reynolds number $Re_\tau$ (right) for cases 445M015C, 445M015, and 618M015 
  in the inflow development and heated sections, shaded gray and red, respectively.}
  \label{solVarCfRe}
\end{figure}

\begin{figure}[pos=htbp]
  \centering
  \begin{minipage}{0.48\columnwidth}
    \centering
    \includegraphics[width=\columnwidth]{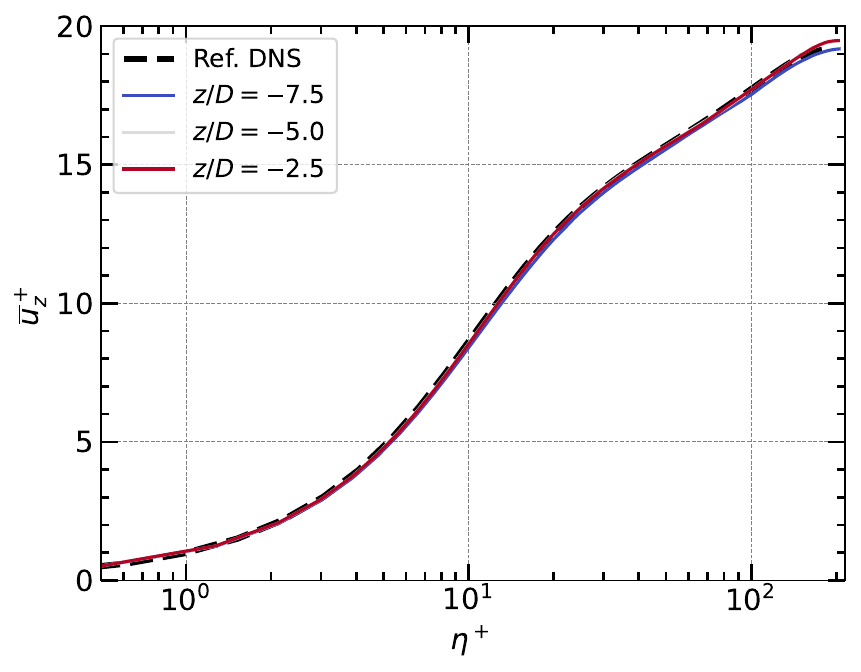}
  \end{minipage}\hfill
  \begin{minipage}{0.48\columnwidth}
    \centering
    \includegraphics[width=\columnwidth]{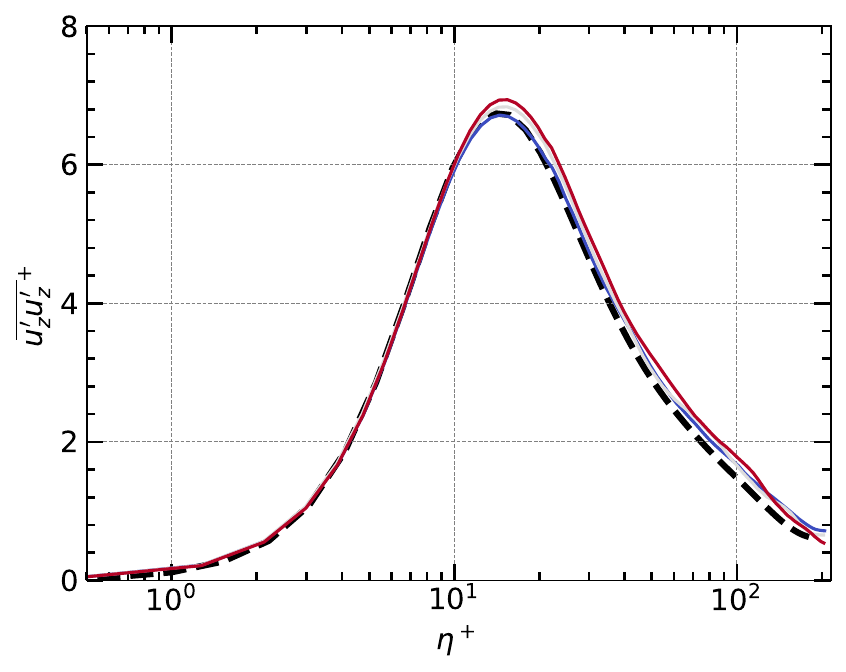}
  \end{minipage}
  \caption{Downstream evolution of the mean streamwise velocity $\overline{u}_z^+$ (left)
  and normal streamwise Reynolds stress $\overline{u_z^\prime u_z^\prime}^+$ plotted against
  the wall-normal distance $\eta^+$, all in plus units for case 618M015. Line colors changing
  from blue to red denote downstream evolution, and the thick black dashed line represents reference
  DNS results of \citet{Pirozzoli_JFM_2021}.}
  \label{solVarProfiles}
\end{figure}

We start with assessing the streamwise evolution of the skin friction coefficient $c_f = 2 \tau_w/(\rho_b U_b^2)$ and the friction Reynolds number $Re_\tau$ for cases 445M015 and 618M015 in Fig.~\ref{solVarCfRe}.
For both cases, $c_f$ and $Re_\tau$ adjust near the inlet to reach a fully-developed state by $z/D \approx -10$, albeit with
slight variations. These results closely agree with estimates from the empirical Blasius relation ($c_f = 0.079\, Re_b^{-0.25}$) evaluated at their respective $Re_{b}$ at $z/D=0$ 
for the two cases and overlaid as thin colored dashed lines. Furthermore, results for the coarse grid case 445M015C overlap with that of the baseline grid indicating that the results
are grid converged. We further compare the downstream evolution of bulk quantities between cases 445M015 and 445M015C, and the error is small ($\sim\mathcal{O}(0.1\%)$, comparison omitted here for brevity).
Next, we assess the downstream evolution of profiles of the mean streamwise velocity $\overline{u}_z^+$ and normal Reynolds stress $\overline{u_z^\prime u_z^\prime}^+$,
plotted against $\eta^+$ for case 618M015 in Fig.~\ref{solVarProfiles}. As expected, the profiles at successive streamwise locations
collapse on top of each other with minor differences observed in $\overline{u_z^\prime u_z^\prime}^+$ past its peak. 
Both sets of profiles also closely agree with the reference DNS data at 
$Re_\tau \approx 180$ \citep{Pirozzoli_JFM_2021} overlaid as black dashed lines.

\subsection{Validation against experimental data}
We first assess the ability of the present DNS framework to reproduce the experimental data of \citet{Shehata_IJHMT_1998},
which includes downstream evolution of bulk quantities and wall-normal profiles of velocity and temperature at select locations.
Grid convergence for the RANS predictions was verified by repeating run 445 on a refined grid with $40\%$ finer resolution 
in each direction over the baseline mesh, resulting in minimal difference for the quantities discussed below 
($\lesssim \mathcal{O}(0.1\%)$, not shown here for brevity).

\begin{figure}[pos=htbp]
  \centering
  \begin{minipage}{0.48\columnwidth}
    \centering
    \includegraphics[width=\columnwidth]{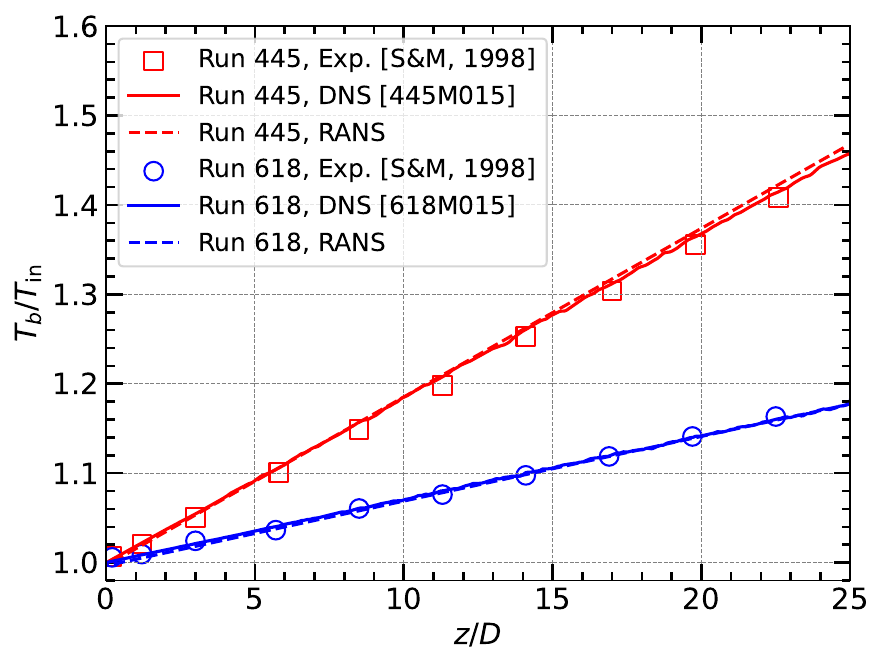}
  \end{minipage}\hfill
  \begin{minipage}{0.48\columnwidth}
    \centering
    \includegraphics[width=\columnwidth]{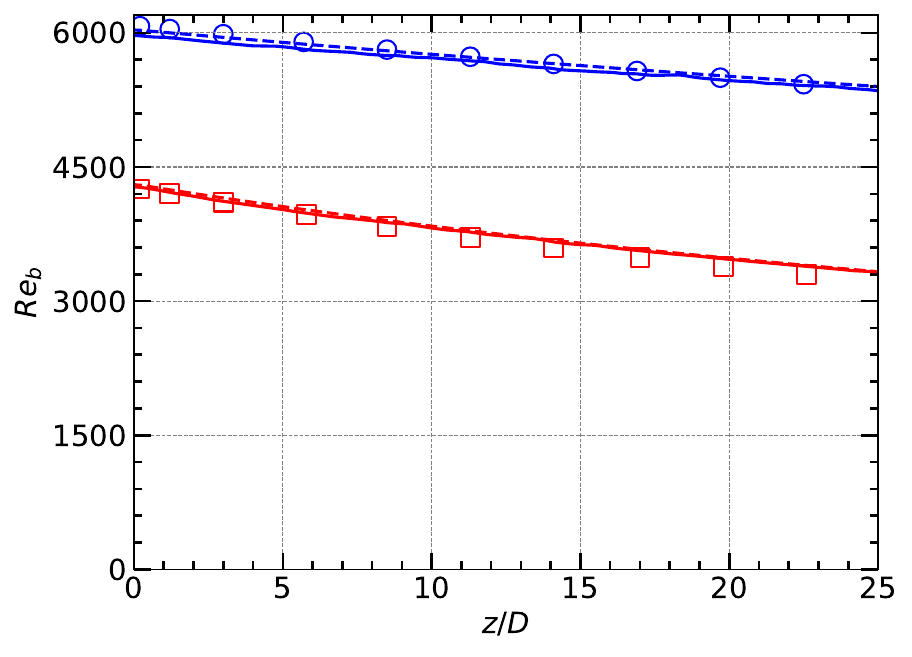}
  \end{minipage}

  \begin{minipage}{0.48\columnwidth}
    \centering
    \includegraphics[width=\columnwidth]{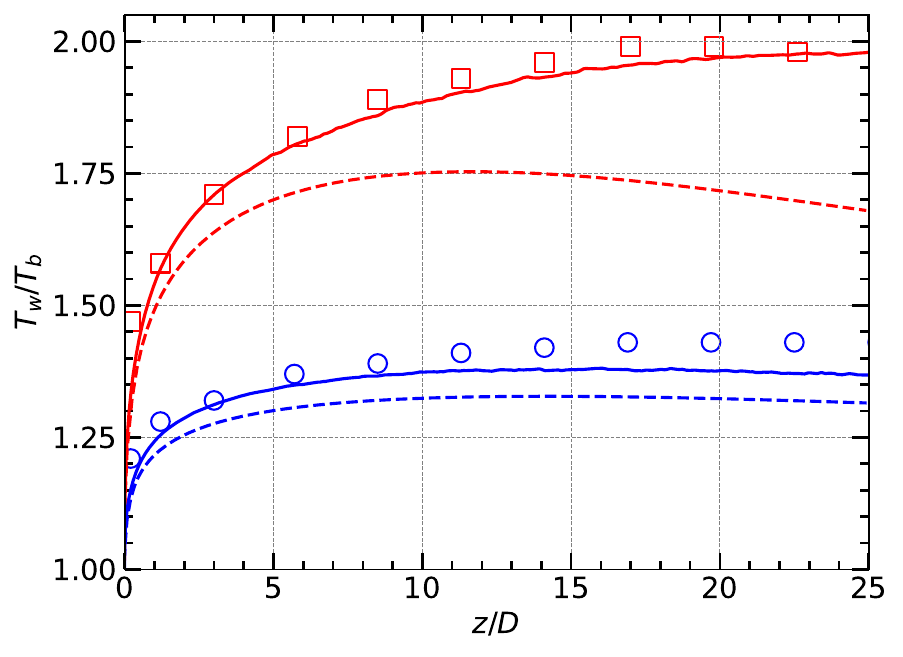}
  \end{minipage}\hfill
  \begin{minipage}{0.48\columnwidth}
    \centering
    \includegraphics[width=\columnwidth]{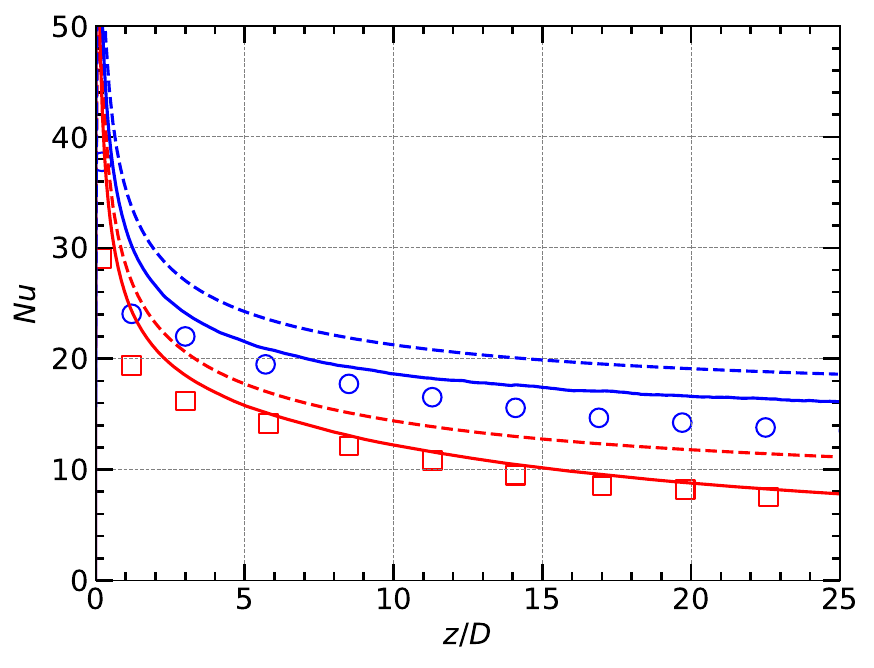}
  \end{minipage}

  \caption{Downstream evolution of bulk quantities from the current DNS (solid lines),
  compared against the experimental data of \citet{Shehata_IJHMT_1998} (scatter symbols)
  and RANS predictions (dashed lines)
  for cases 445M015 (colored in red) and 618M015 (colored in blue). 
  Top row: bulk-to-inlet temperature ratio $T_b/T_\mathrm{in}$ and bulk Reynolds number $Re_b$; 
  bottom row: wall-to-bulk temperature ratio $T_w/T_b$ and Nusselt number $Nu$.}
  \label{valBulkQuant}
\end{figure}

We start by discussing the downstream evolution of bulk quantities in Fig.~\ref{valBulkQuant}. The DNS and RANS predictions
of $T_b$ and $Re_b$ agree well with the experiments for both test cases. This is expected since the growth of $T_b$ is set by the energy balance
$dT_b/dz = 4\,q_w/(\rho_b U_b D C_p)$ at low-Mach, and $Re_b (=\rho_b U_b D/\mu_b)$ then varies only through $\mu_b(T_b)$ as $\rho_b U_b$ 
is fixed by the imposed mass flux. Results for wall-to-bulk temperature ratio $T_w/T_b$ and the Nusselt number $Nu = q_w D/(\kappa_b (T_w - T_b))$
highlight the differences better. Current DNS results agree well with the experimental data, with the slightly larger mismatch for run 618 compared to that for run 445, consistent
with the results of these same cases in \citet{Bae_PoF_2006}.
However, RANS underpredicts $T_w/T_b$, more so for the strongly-heated run 445, resulting in an equivalent
overprediction in \textit{Nu}. 

\begin{figure}[pos=htbp]
  \centering
  \begin{minipage}{0.48\columnwidth}
    \centering
    \includegraphics[width=\columnwidth]{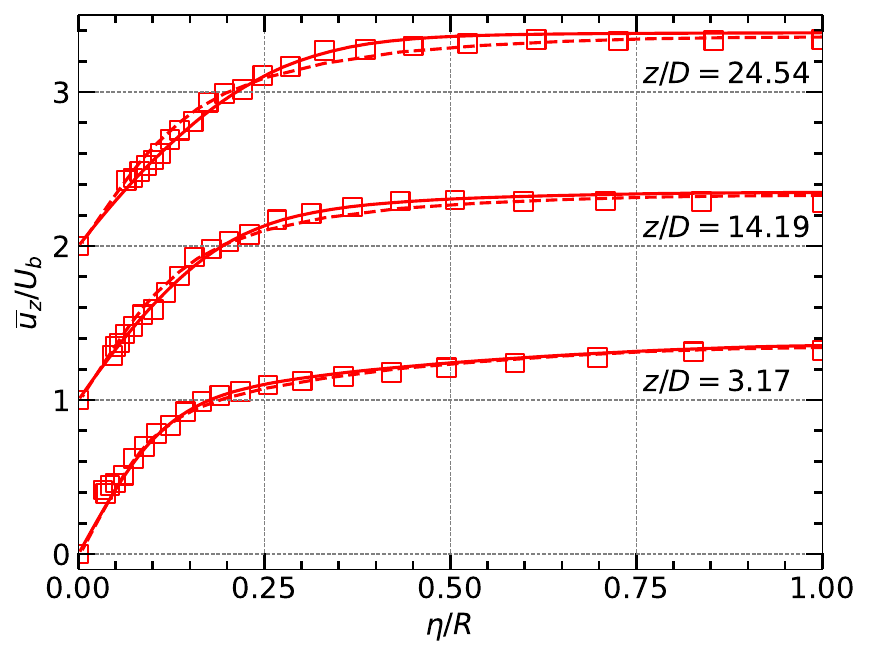}
  \end{minipage}\hfill
  \begin{minipage}{0.48\columnwidth}
    \centering
    \includegraphics[width=\columnwidth]{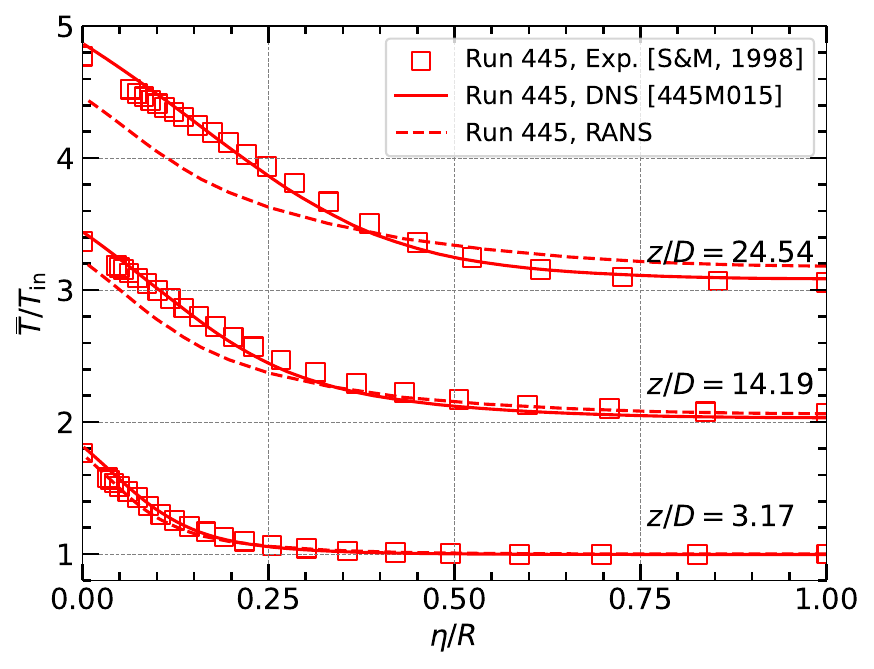}
  \end{minipage}

  \begin{minipage}{0.48\columnwidth}
    \centering
    \includegraphics[width=\columnwidth]{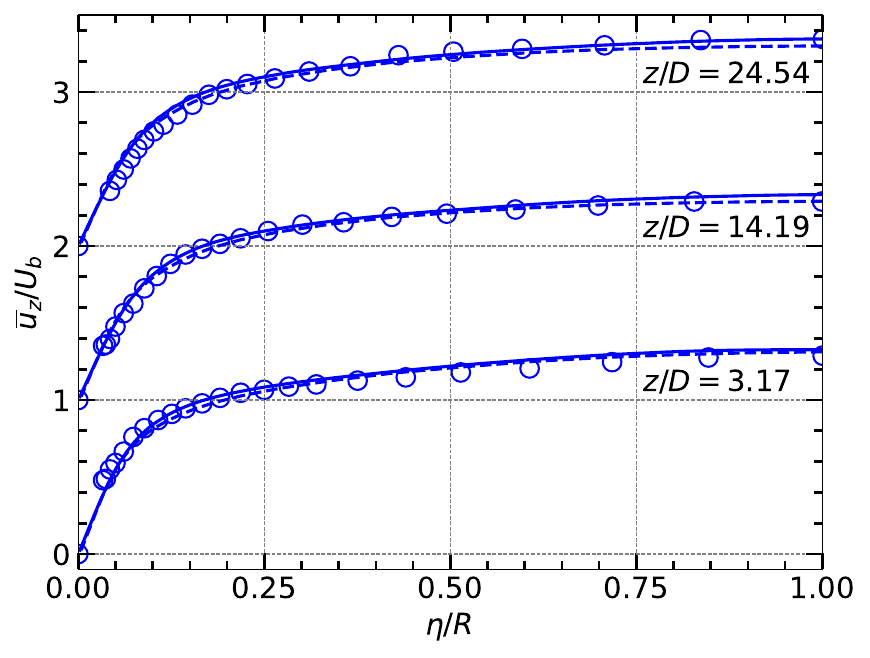}
  \end{minipage}\hfill
  \begin{minipage}{0.48\columnwidth}
    \centering
    \includegraphics[width=\columnwidth]{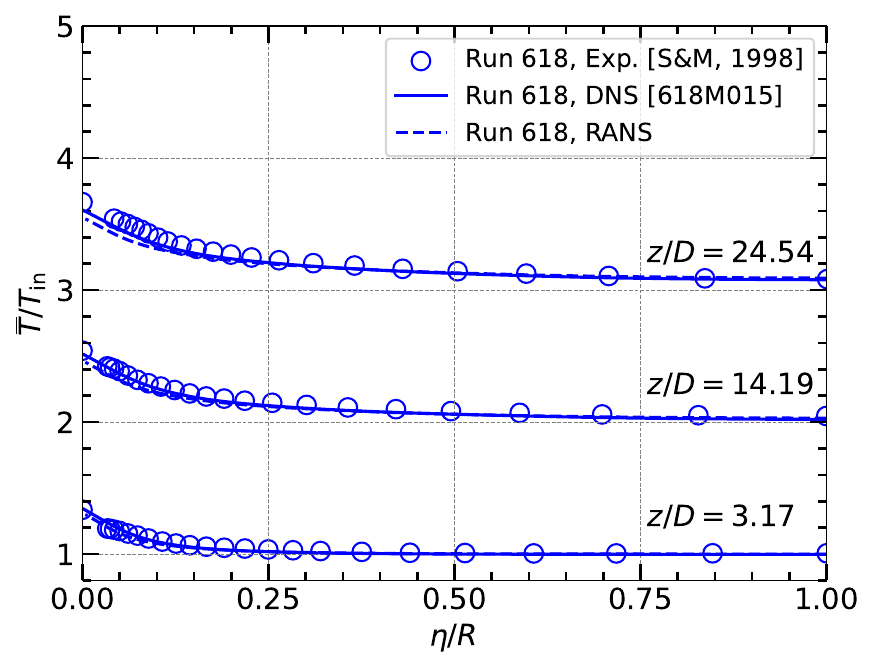}
  \end{minipage}

  \caption{Downstream evolution of the wall-normal profiles of mean streamwise velocity (left column)
  and mean temperature (right column) for the current DNS (solid lines), compared against
  the experimental data of \citet{Shehata_IJHMT_1998} (scatter symbols) and RANS predictions (dashed lines) for cases 445M015 (colored in red, top row)
  and 618M015 (colored in blue, bottom row) at three downstream locations common to both cases.
  The ordinate of the profiles is successively shifted by one unit for each downstream location for presentation clarity.}
  \label{valProfiles}
\end{figure}

Next, we compare the wall-normal profiles of the mean streamwise velocity and temperature in Fig.~\ref{valProfiles} at three streamwise locations,
namely $z/D \approx 3.17, 14.19$, and $24.54$. DNS profiles agree well with the experimental data for both cases at all streamwise locations, whereas
RANS velocity profiles show only minor differences relative to DNS, again more so for run 445. Temperature profiles predicted by RANS show larger differences with
downstream evolution, where it under- and over-predicts near the wall and in the core, respectively, resulting in a flatter profile. 
These differences, together with the results shown in Fig.~\ref{valBulkQuant} above, are consistent with RANS predicting stronger near-wall turbulence, which is
expected since the $k-\omega$ SST model is better suited for fully turbulent flows. Based on these comparisons, we conclude that the present compressible DNS framework 
is validated against experimental data, whereas the RANS model has limited accuracy
in predicting strongly-heated laminarizing pipe flows.

\subsection{Assessment of compressibility effects}
We now examine how compressibility effects alter laminarization in
strongly heated pipe flow by comparing the baseline case 445M015 
($M_{b,\mathrm{in}} = 0.15$) discussed so far with cases 445M025 and 445M030
at higher inlet Mach numbers of $M_{b,\mathrm{in}} = 0.25$, and $0.30$, respectively.
All three cases have the same inlet $Re_{b}$ and $q_w^+$ (see Table~\ref{tableCases}).
These effects are discussed starting with the downstream evolution of bulk quantities, 
followed by wall-normal profiles of mean flow and turbulence statistics, and finally instantaneous flow
visualizations.

\subsubsection{Bulk quantities}
\begin{figure}[pos=htbp]
  \centering
  \begin{minipage}{0.48\columnwidth}
    \centering
    \includegraphics[width=\columnwidth]{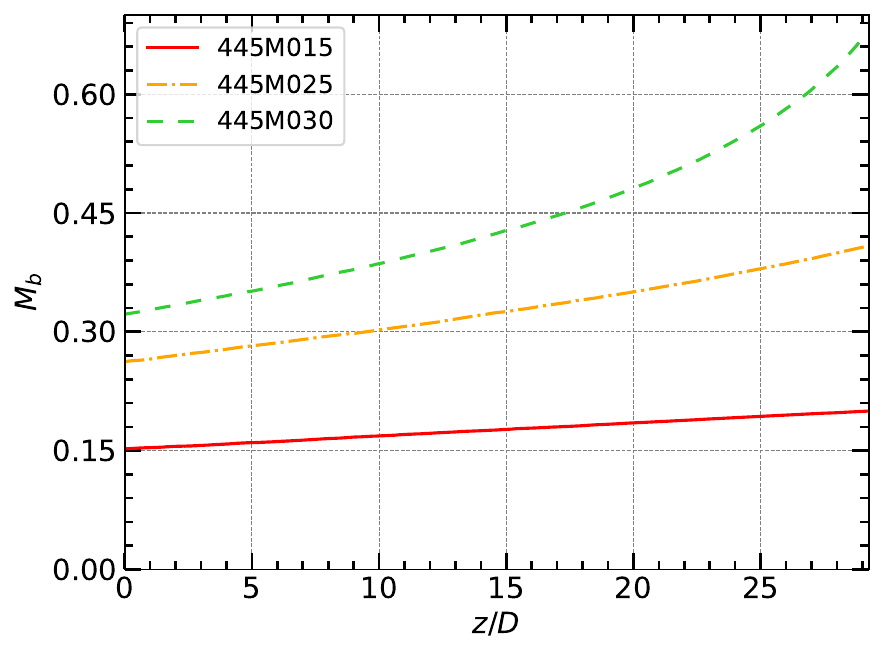}
  \end{minipage}\hfill
  \begin{minipage}{0.48\columnwidth}
    \centering
    \includegraphics[width=\columnwidth]{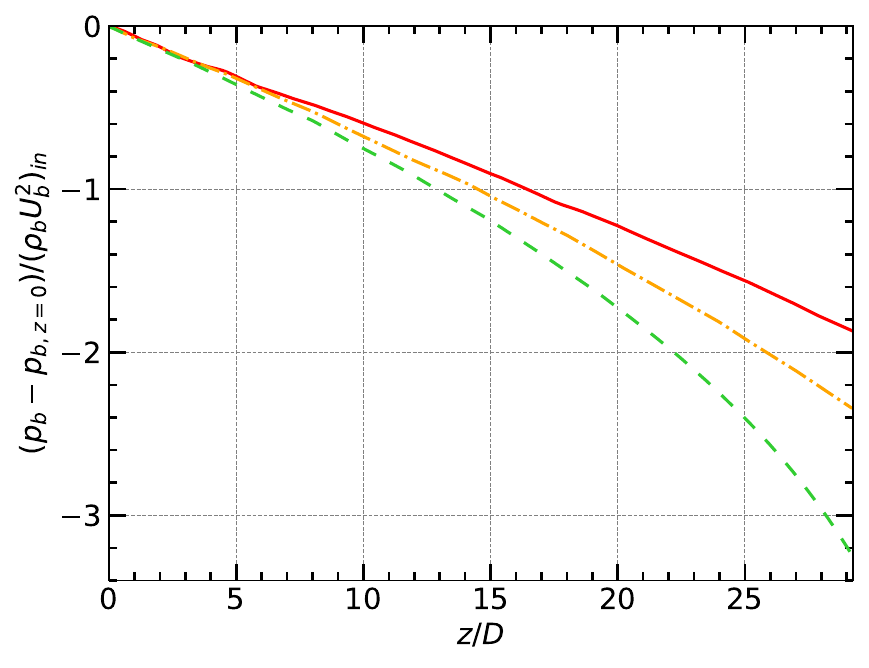}
  \end{minipage}

  \begin{minipage}{0.48\columnwidth}
    \centering
    \includegraphics[width=\columnwidth]{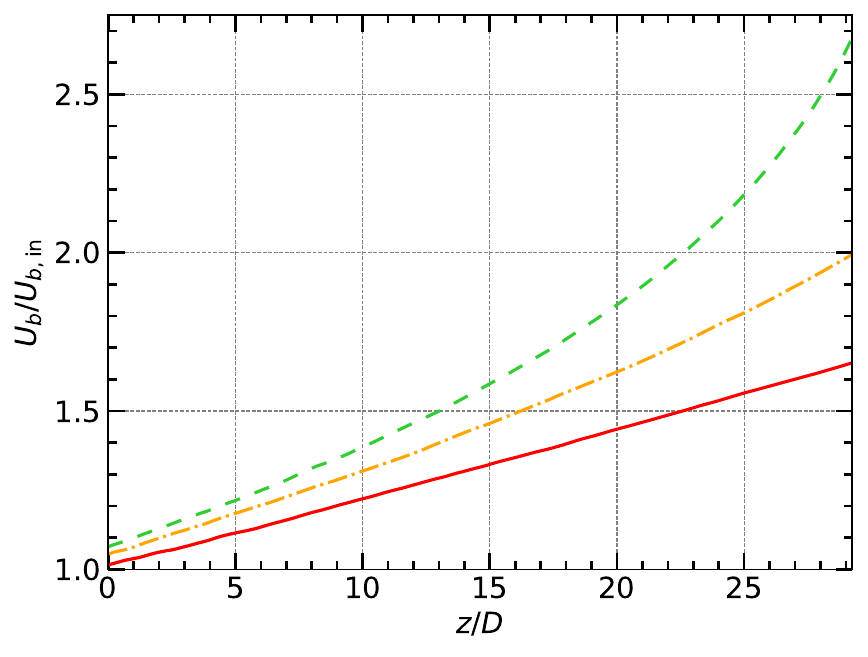}
  \end{minipage}\hfill
  \begin{minipage}{0.48\columnwidth}
    \centering
    \includegraphics[width=\columnwidth]{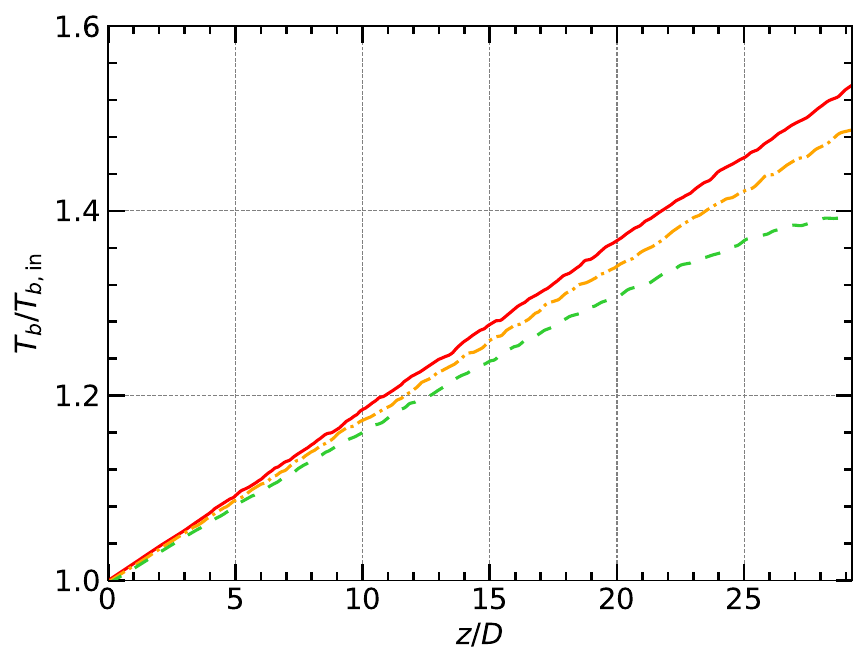}
  \end{minipage}

  \caption{Downstream evolution of bulk quantities for cases 445M015 (red solid lines),
  445M025 (orange dash-dot lines) and 445M030 (green dashed lines) in the heated section. Top row: bulk Mach number and 
  bulk pressure relative to its value at $z=0$; bottom row: bulk velocity and temperature normalized 
  by their respective inlet bulk states.}
  \label{bulkQuantCompEffects}
\end{figure}

The downstream evolution of bulk quantities, namely the Mach number, pressure (relative to $z/D = 0$),
velocity, and temperature, is shown in Fig.~\ref{bulkQuantCompEffects}. $M_b$ and $U_b$ at $z/D = 0$ 
are slightly larger than their inlet values due to the upstream flow development in the adiabatic section ($z/D < 0$).
Clearly, the bulk quantities become increasingly sensitive to $M_{b,\mathrm{in}}$ at larger $z/D$, consistent with the one-dimensional 
compressible flow theory for a constant area duct with wall heating and friction \citep{Shapiro_Book_1953}. From the theory,
the pressure response to comparable heating and friction scales approximately as $\gamma M_b^2/(1-M_b^2)$. Hence, at higher $M_{b,\mathrm{in}}$,
a larger pressure drop is expected that grows further as $M_b$ increases downstream. As density decreases due to wall heating and pressure
drop, the flow accelerates to preserve mass flux, resulting in an increasing $U_b$, whose response is amplified by $1/(1-M_b^2)$. 
Since $q_w^+$ is fixed, the rise in bulk total enthalpy is identical across all cases. However, the stronger acceleration at higher $M_{b,\mathrm{in}}$
results in a larger share of the added heat appearing as kinetic energy, consistent with the slower growth of $T_b$.

\begin{figure}[pos=htbp]
	\centering
	\includegraphics[width=0.5\columnwidth]{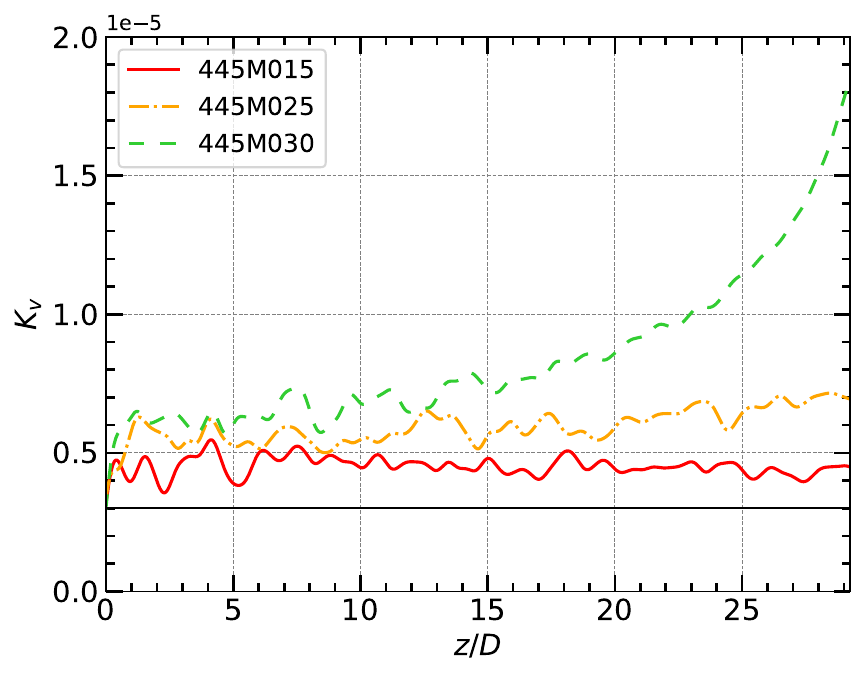}
	\caption{Downstream evolution of the acceleration parameter $K_v$ for cases
  445M015 (solid red line), 445M025 (orange dash-dot line), and 445M030 (green dashed line) in the heated section.
  The horizontal black line represents the approximate threshold~\citep{McEligot_NED_2004} 
  above which flow tends to a quasi-laminar state.}
	\label{figKvComp}
\end{figure}

The bulk flow acceleration corresponds to a favorable streamwise pressure gradient that contributes to laminarization of wall-bounded turbulence \citep{Piomelli_PoF_2013}.  
Its strength is typically quantified using the acceleration parameter $K_v = (\nu_b/U_b^2)\,dU_b/dz$~\citep{McEligot_IJHMT_1970}, which is shown in Fig.~\ref{figKvComp} for the present cases. 
\citet{McEligot_NED_2004} recommended a critical value of $K_v \approx 2-3 \times {10}^{-6}$, beyond which the flow tends to a quasi-laminar state, in a low-Mach regime. In the present cases, $K_v$
exceeds this upper threshold (marked as solid black line) for all three cases over the entire heated section and the trends differ with Mach number. For the baseline case 445M015, $K_v$ remains approximately 
constant, whereas it monotonically increases downstream at higher $M_{b,in}$, most notably so for case 445M030. These observations suggest that the tendency of the flow to laminarize becomes stronger
with increasing Mach number.  

\begin{figure}[pos=htbp]
	\centering
	\includegraphics[width=0.5\columnwidth]{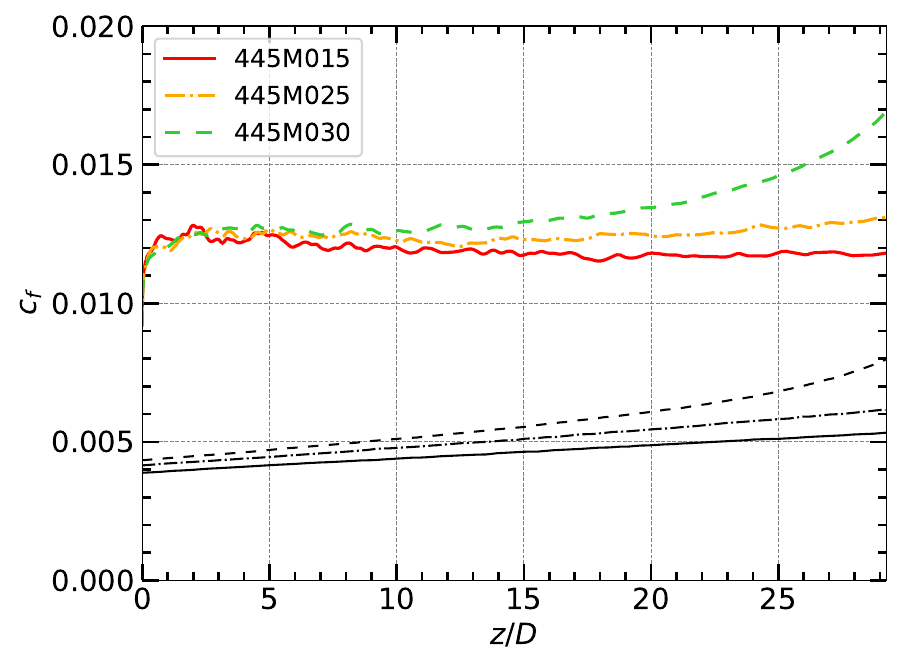}
	\caption{Downstream evolution of the skin friction coefficient $c_f$ for cases
  445M015 (solid red line), 445M025 (orange dash-dot line), and 445M030 (green dashed line) in the heated section.
  The thin black lines with matching linestyles correspond to predictions made using an empirical modified Fanning friction
  factor relation for compressible laminar flow~\citep{Asako_IJHMT_2005} for the respective cases.}
	\label{figCfComp}
\end{figure}

To assess this further, we next examine the downstream evolution of $c_f$ in Fig.~\ref{figCfComp}. In the low-Mach limit, $c_f$ is expected to decrease as the flow laminarizes. For the baseline case 445M015, $c_f$ only decreases slightly, whereas it increases downstream
for the other two cases at higher $M_{b,\mathrm{in}}$, indicative of competing compressibility effects. To further analyze the effect of $M_b$ on $c_f$, we overlay predictions from the empirical modified Fanning friction factor relation for compressible laminar flow~\citep{Asako_IJHMT_2005} for all three cases
as thin black lines in Fig.~\ref{figCfComp}. The predictions disagree quantitatively, which is expected since the flow remains turbulent, at least partially. Still, the predictions agree qualitatively with an increasing trend for $c_f$ for cases 445M025 and 445M030.
This suggests that compressibility effects are present, and the resulting laminarized state at higher Mach numbers is different from the low-Mach limit. 

\subsubsection{Mean flow and turbulence statistics}
\begin{figure}[pos=htbp]
  \centering
  \begin{minipage}{0.48\columnwidth}
    \centering
    \includegraphics[width=\columnwidth]{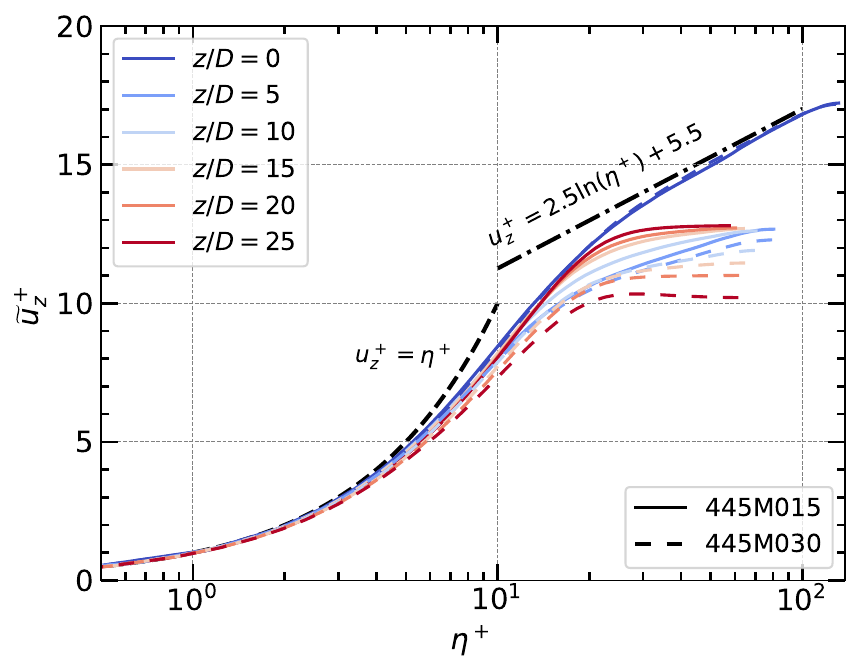}
  \end{minipage}\hfill
  \begin{minipage}{0.48\columnwidth}
    \centering
    \includegraphics[width=\columnwidth]{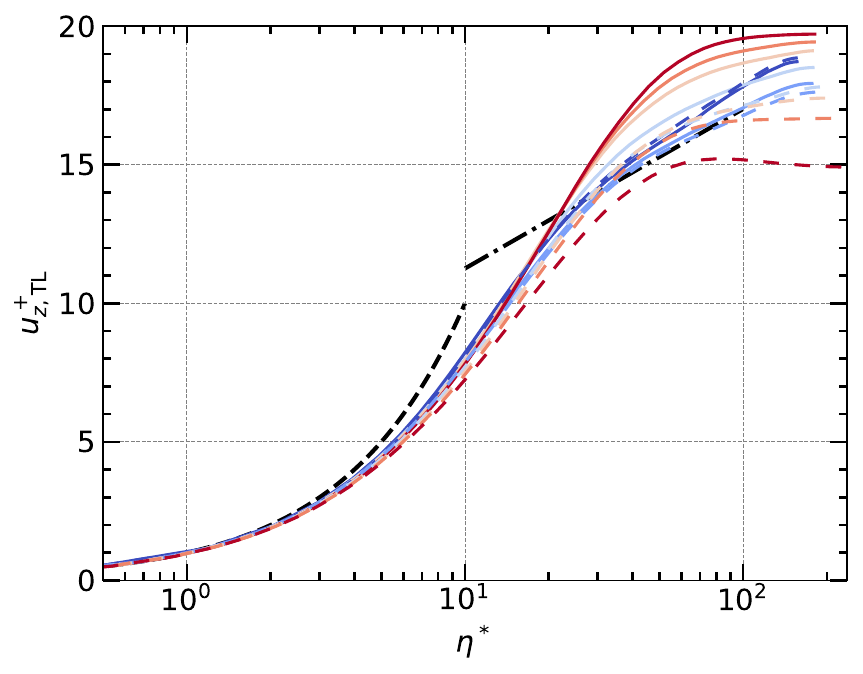}
  \end{minipage}

  \begin{minipage}{0.48\columnwidth}
    \centering
    \includegraphics[width=\columnwidth]{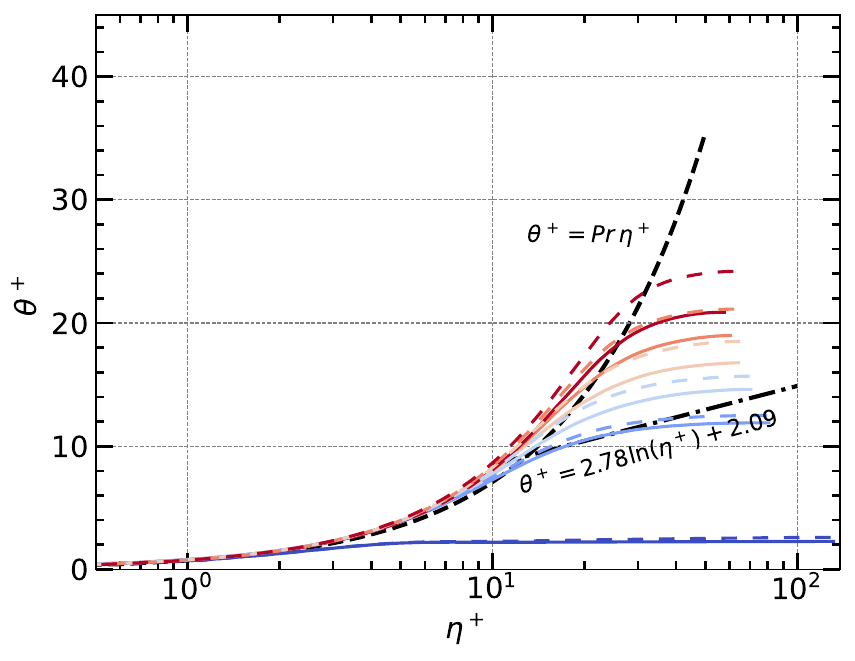}
  \end{minipage}\hfill
  \begin{minipage}{0.48\columnwidth}
    \centering
    \includegraphics[width=\columnwidth]{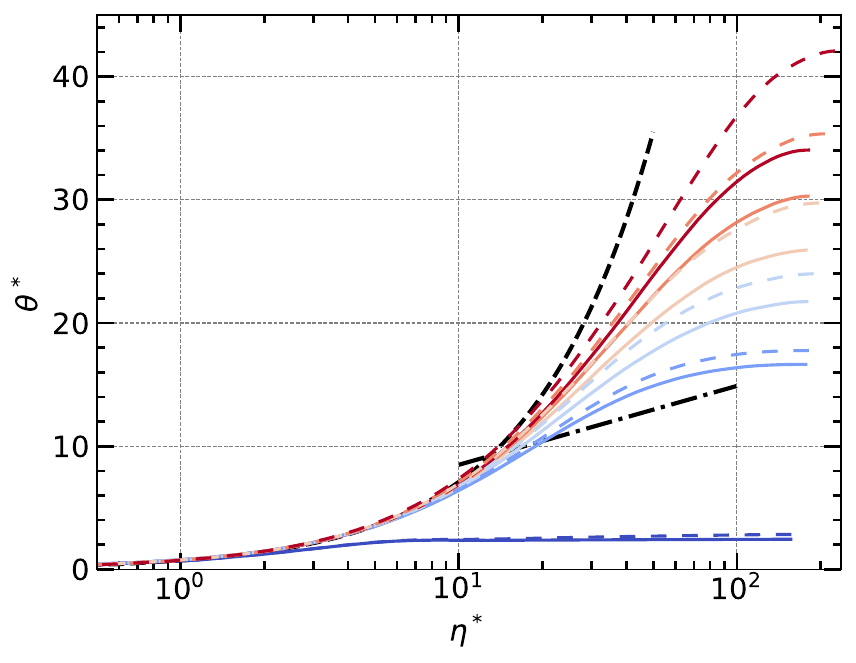}
  \end{minipage}

  \caption{Downstream evolution of wall-normal profiles of velocity (top row) and temperature (bottom row)
  in the heated section represented by line colors changing
  from blue to red for cases 445M015 (solid lines) and 445M030 (dashed lines). 
  Figures in left column show profiles scaled with the wall quantities. Figures in the right column show the same profiles as left column but
  scaled with local mean fluid properties. The definition of reference lines (thick black dashed and dash-dot lines)
  for both velocity and temperature are common in left and right columns.}
  \label{meanProfilesCompEffects}
\end{figure}

With this insight, we next discuss the downstream evolution of wall-normal profiles of mean streamwise velocity $\widetilde{u}_z^+$
and temperature $\theta^+ = (T_w - \widetilde{T})/T_\tau$ shown in the left column of Fig.~\ref{meanProfilesCompEffects}.
Here, $T_\tau = q_w/(\rho_w C_p u_\tau)$ is the friction temperature, and $\widetilde{\psi} = \overline{\rho \psi}/\overline{\rho}$ denotes density-weighted Favre-averaging. 
For brevity, we only compare profiles for the lowest and highest Mach number cases (445M015 and 445M030)
since case 445M025 shows intermediate behavior. The profiles of $\widetilde{u}_z^+$ for the two cases differ in two main aspects
for $z/D > 0$. First is the shift in $\widetilde{u}_z^+$ near the centerline which varies inversely with $c_f$ (Fig.~\ref{figCfComp}).
Initially, profiles for both cases shift downward relative to the log-law (overlaid as black dash-dot line), following which they gradually
move upwards and nearly overlap for case 445M015 where $c_f$ becomes approximately constant, whereas they shift further downwards for case 445M030,
where $c_f$ increases rapidly. Second, the qualitative shape of the profiles changes once the log-like region at $z/D = 0$ disappears downstream in both cases.
Profiles for case 445M015 become flat near the centerline, whereas a weak local maximum develops near $\eta^+ \approx 20$ by $z/D = 25$ for
case 445M030.

\begin{figure}[pos=htbp]
  \centering
  \begin{minipage}{0.48\columnwidth}
    \centering
    \includegraphics[width=\columnwidth]{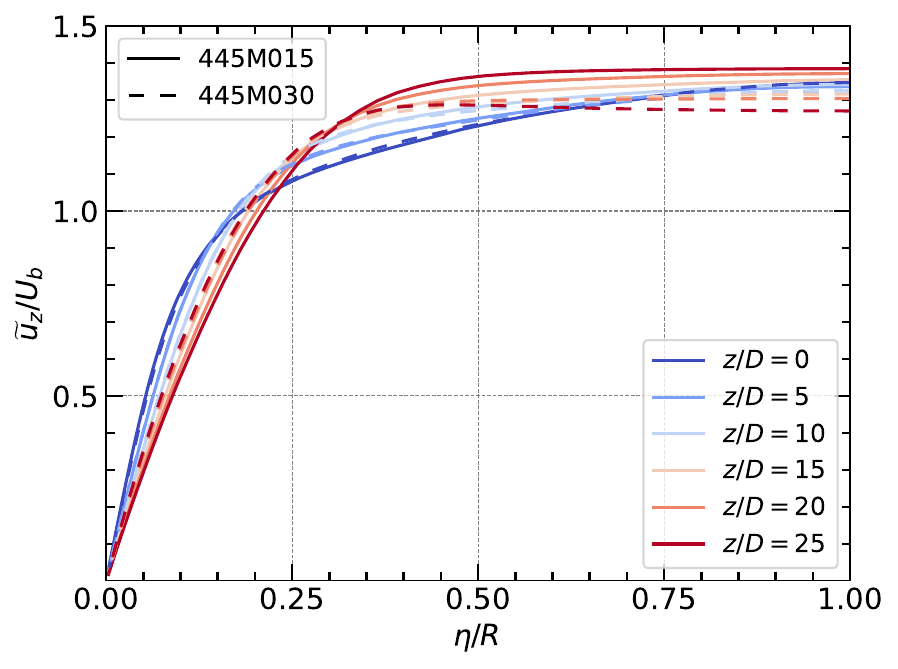}
  \end{minipage}\hfill
  \begin{minipage}{0.48\columnwidth}
    \centering
    \includegraphics[width=\columnwidth]{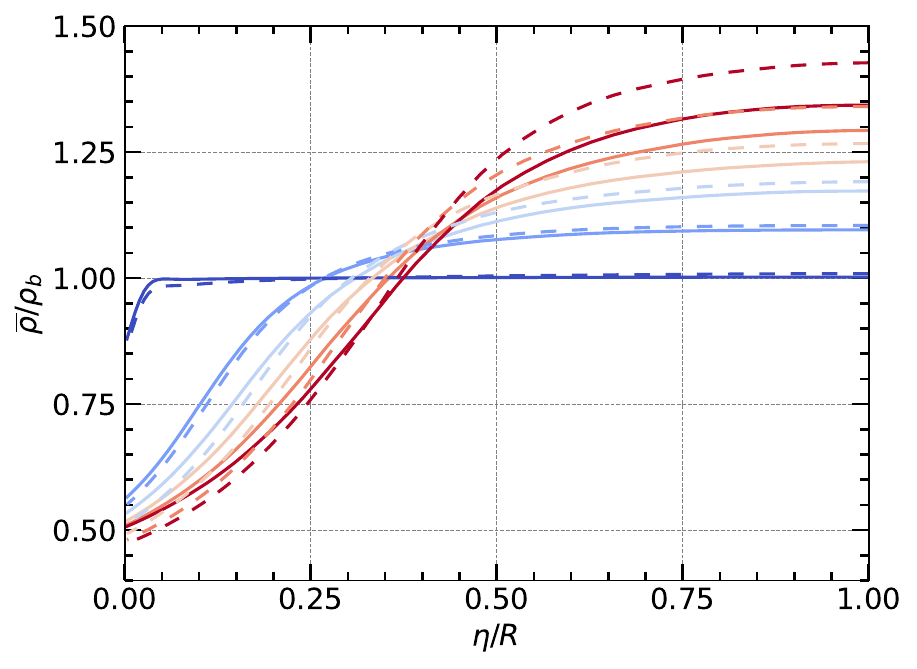}
  \end{minipage}
  \caption{Downstream evolution of wall-normal profiles of mean streamwise velocity (left) and mean density (right), normalized by their local bulk states
  and plotted in outer scaling for cases 445M015 (solid lines) and 445M030 (dashed lines). Line colors changing from blue to red denote downstream evolution.}
  \label{profilesOuterScaling}
\end{figure}

To elucidate this shift of the velocity peak, we plot the same velocity profiles, along with that of mean density, in outer scaling in Fig.~\ref{profilesOuterScaling}. 
The lower near-wall density relative to the core for case 445M030 is in line with the $\theta^+$ profiles in Fig.~\ref{meanProfilesCompEffects}. 
The pressure variation is relatively small in the radial direction and is omitted here. Consequently, the near-wall fluid in that case experiences stronger 
acceleration relative to the heavier fluid in the core, under the streamwise pressure gradient enhanced at high $M_b$, analogous to buoyancy effects in heated 
vertical pipe flows~\citep{He_JFM_2021}. As a result, while the velocity profile is initially flattened (similar to case 445M015), the stronger near-wall 
acceleration causes the velocity maxima to shift from the pipe center towards the wall at downstream locations, resembling an M-shaped 
profile~\citep{He_JFM_2021,Chu_JFM_2024}, even without gravity. 
We consider this acceleration-induced pseudo-buoyancy to be a distinctive effect of gas compressibility that modifies the velocity and 
temperature profiles during heat-induced laminarization.

For high-speed wall-bounded flows with strong mean property variations, transformation kernels have
been developed that account for these variations in the mean velocity (e.g.~\citep{VanDriest_JAS_1951,Danberg_Thesis_1964,Trettel_PoF_2016,Patel_JFM_2016,Griffin_PNAS_2021,Hasan_PRF_2023}), such that it can be compared 
against the universal law of the wall in the incompressible limit.
Here, we use the Trettel-Larsson transform \citep{Trettel_PoF_2016,Patel_JFM_2016} (denoted with subscript TL) defined as 
\begin{equation}
  u^+_{z,\mathrm{TL}} = \int_0^{\widetilde{u}_z^+} \dfrac{\delta_\nu^*}{\delta_\nu} \dfrac{d\eta^*}{d\eta^+} \underbrace{\sqrt{\dfrac{\overline{\rho}}{\rho_w}}}_\text{VD}\, d\widetilde{u}_z^+ 
  \label{tlTransformEq}
\end{equation}
to assess how much of the observed change in $\widetilde{u}_z^+$ can be attributed to variable fluid properties. Here, $\delta_\nu^* = \nu/u_\tau^*$ is semi-local viscous length
scale defined using $u_\tau^* = \sqrt{\tau_w/\rho}$, and $\eta^* = \eta/\delta_\nu^*$ is the semi-local wall distance. 
While the Van Driest transformation (kernel marked by subscript VD in Eqn.~\eqref{tlTransformEq}) has been commonly used in previous studies~\citep{Bae_PoF_2006},
it is known to be less accurate for diabatic walls~\citep{Trettel_PoF_2016}. The TL transform improves on it by accounting for variations in both density and viscosity, motivating its usage in the present study. 
Following \citet{Chu_IJHMT_2016}, we also account for mean property variations in the temperature profile by computing
$\theta^* = (T_w - \widetilde{T})/T_\tau^*$, where $T_\tau^* = q_w/(\rho C_p u_\tau^*)$. The downstream evolution of both $u_{z,\mathrm{TL}}^+$ and $\theta^*$ is plotted against $\eta^*$
in the right column of Fig.~\ref{meanProfilesCompEffects}.
The transformed $u_{z,\mathrm{TL}}^+$ profiles for both cases predominantly differ from $\widetilde{u}_z^+$ in the vertical
offset near the centerline, whereas qualitative differences remain and the profiles do not collapse. This differs from the Van Driest-transformed
profiles for the low-Mach run 445 in \citet{Bae_PoF_2006}, which stay below the log-law line at all downstream locations. 
For the low-Mach case 445M015, $u_{z,\mathrm{TL}}^+$ profiles progressively shift above the log-law with downstream evolution, which is typically
observed in laminarization~\citep{Chu_IJHMT_2016}. Since the VD transformed profiles in \citet{Bae_PoF_2006} do not show a significant vertical shift,
the TL transform appears to isolate the effect of variable fluid properties on laminarization more clearly.
For case 445M030, the profiles shift downwards from the log-law with downstream evolution, indicative of compressibility
effects altering the laminarized flow state, and consistent with the observations made for $c_f$ in Fig.~\ref{figCfComp}.
The profiles of $\theta^*$ shift towards the relation $\theta^* = Pr\, \eta^*$ (black dashed line) with downstream evolution, more so for case 445M030,
indicating a thickening of the conduction sublayer and reduced contribution of turbulent heat transport near the wall. 
Together, these trends point towards the mean flow being affected by both variable fluid properties and laminarization,
with the latter strongly affected at higher Mach numbers. 

\begin{figure}[pos=htbp]
  \centering
  \begin{minipage}{0.48\columnwidth}
    \centering
    \includegraphics[width=\columnwidth]{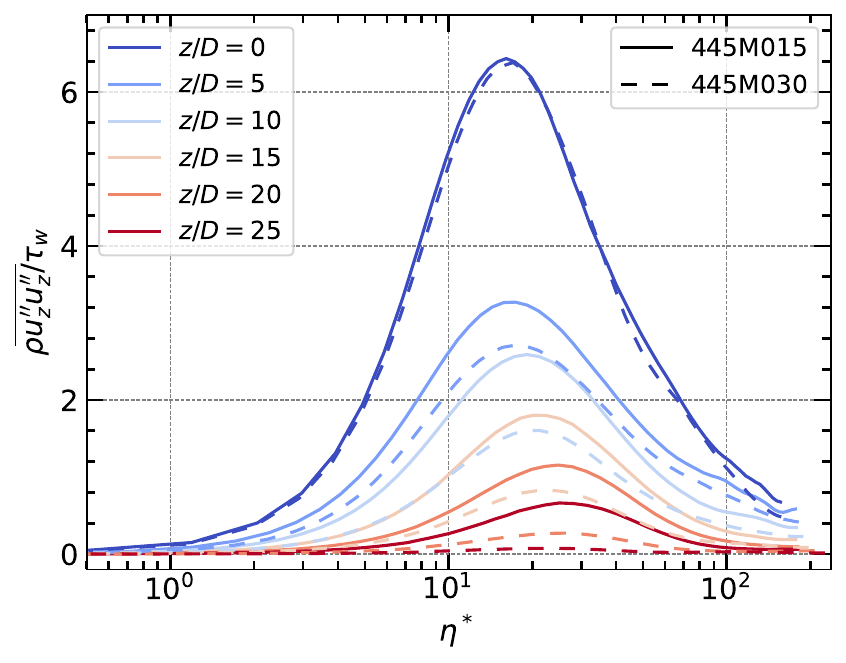}
  \end{minipage}\hfill
  \begin{minipage}{0.48\columnwidth}
    \centering
    \includegraphics[width=\columnwidth]{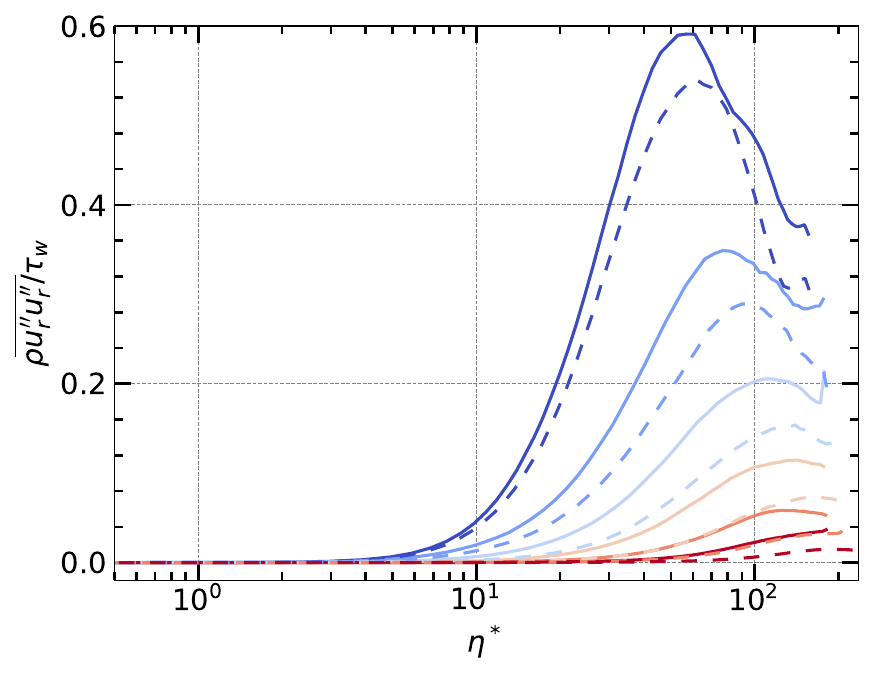}
  \end{minipage}

  \begin{minipage}{0.48\columnwidth}
    \centering
    \includegraphics[width=\columnwidth]{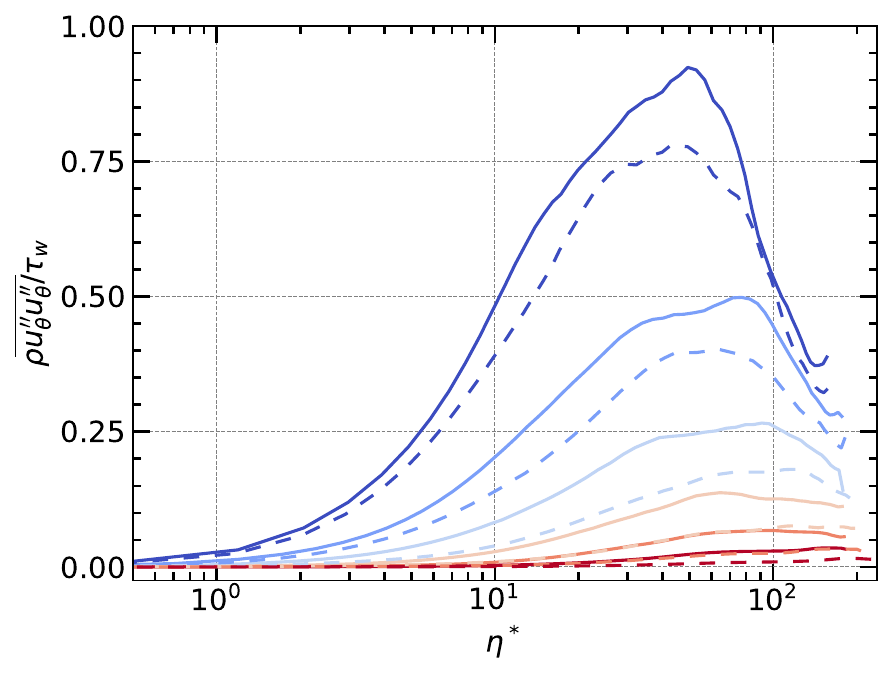}
  \end{minipage}\hfill
  \begin{minipage}{0.48\columnwidth}
    \centering
    \includegraphics[width=\columnwidth]{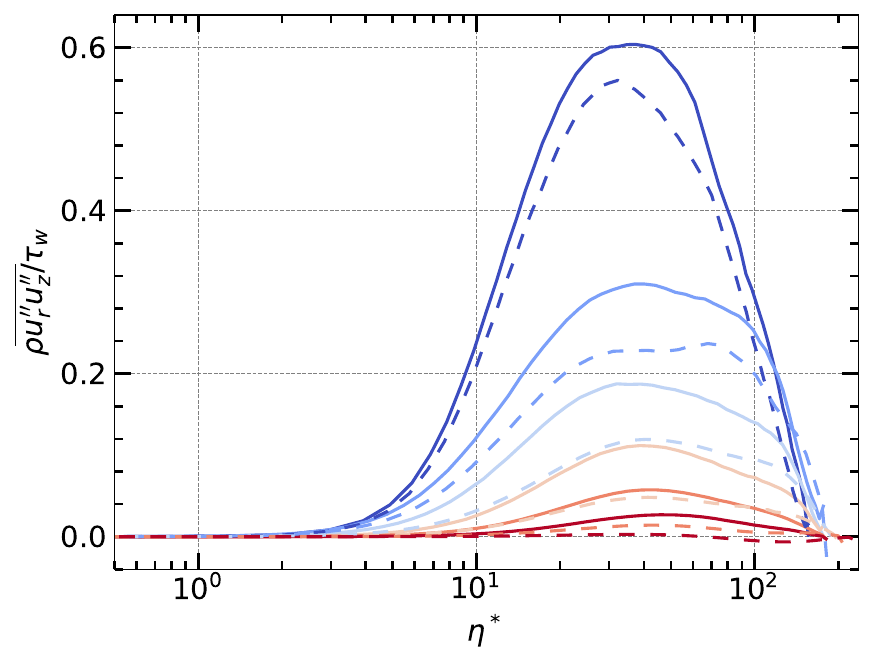}
  \end{minipage}

  \caption{Downstream evolution of wall-normal profiles of Reynolds stress tensor components 
  in the heated section represented by line colors changing from blue to red for cases 445M015 
  (solid lines) and 445M030 (dashed lines).}
  \label{figRuiujProfiles}
\end{figure}

\begin{figure}[pos=htbp]
	\centering
	\includegraphics[width=0.5\columnwidth]{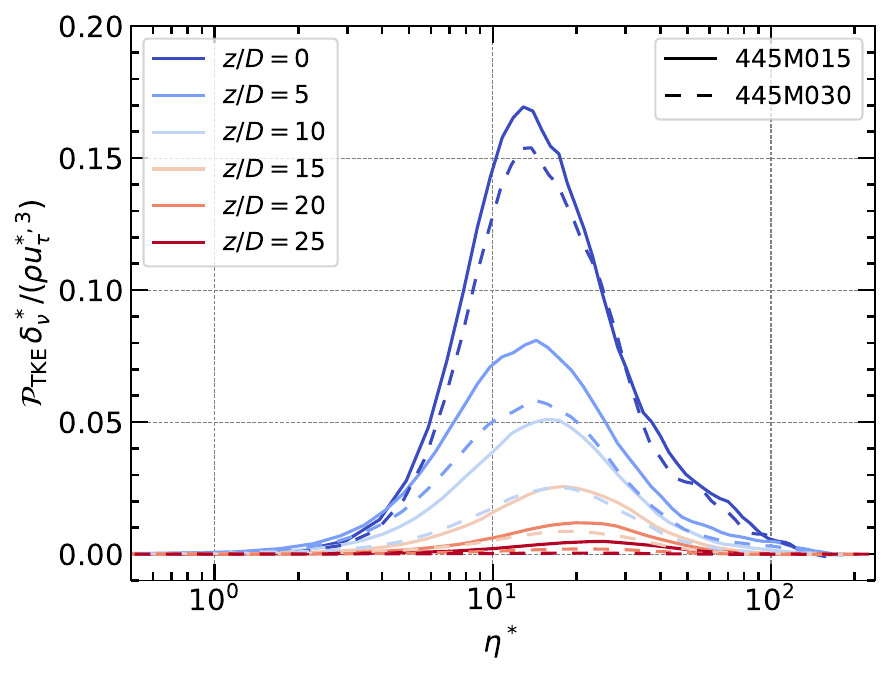}
	\caption{Downstream evolution of wall-normal profiles of turbulent kinetic
  energy production in the heated section represented by line colors changing from blue to red for cases 445M015 
  (solid lines) and 445M030 (dashed lines).}
	\label{figProdTKE}
\end{figure}

Next, we assess the impact of compressibility effects on turbulence by comparing the
downstream evolution of the Reynolds stress tensor components 
$\overline{\rho u_i^{\prime \prime} u_j^{\prime \prime}}/\tau_w$ in Fig.~\ref{figRuiujProfiles}.
Here, $u_i^{\prime \prime} = u_i - \widetilde{u}_i$ are instantaneous fluctuations about the Favre-averaged velocity components,
and we limit the comparison to the statistically non-zero components, namely the three normal stresses and the dominant shear stress component. 
Overall, the components show a monotonic decay starting from their fully-developed state at $z/D = 0$, indicating a progressive suppression of turbulence.
The decay is stronger at higher Mach number, with the peak values differing by about an order of magnitude by $z/D = 25$, consistent with stronger $K_v$
for this case (Fig.~\ref{figKvComp}). 
The reduction in Reynolds stresses is assessed in terms of turbulence kinetic energy production, computed as
\begin{equation}
  \mathcal{P}_\mathrm{TKE} = -\left[\overline{\rho u_z^{\prime \prime} u_z^{\prime \prime}}\dfrac{\partial \widetilde{u}_z}{\partial z} + \overline{\rho u_r^{\prime \prime} u_z^{\prime \prime}}\left(\dfrac{\partial \widetilde{u}_z}{\partial r} + \dfrac{\partial \widetilde{u}_r}{\partial z}\right)\right], 
\end{equation}
where the streamwise gradients are retained due to flow acceleration, and remaining terms were omitted as they were found to be negligible.
As shown in Fig.~\ref{figProdTKE}, normalized $\mathcal{P}_\mathrm{TKE}$ decays monotonically downstream with a similar dependence on $M_{b,\mathrm{in}}$ to the Reynolds 
stresses (Fig.~\ref{figRuiujProfiles}), supporting the observed suppression of turbulence accelerated with increase in $M_b$. 

\begin{figure}[pos=htbp]
	\centering
	\includegraphics[width=0.5\columnwidth]{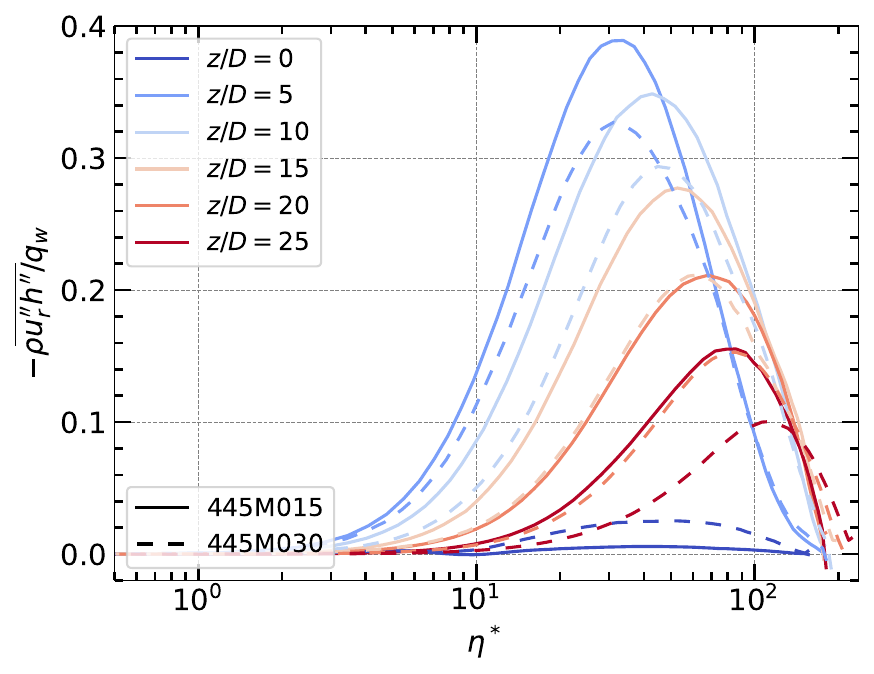}
	\caption{Downstream evolution of wall-normal profiles of radial component of the
  turbulent heat flux in the heated section represented by line colors changing from blue to red for cases 445M015 
  (solid lines) and 445M030 (dashed lines).}
	\label{figTurbHeatFluxComp}
\end{figure}

\begin{figure}[pos=htbp]
  \centering
  \begin{minipage}{0.48\columnwidth}
    \centering
    \includegraphics[width=\columnwidth]{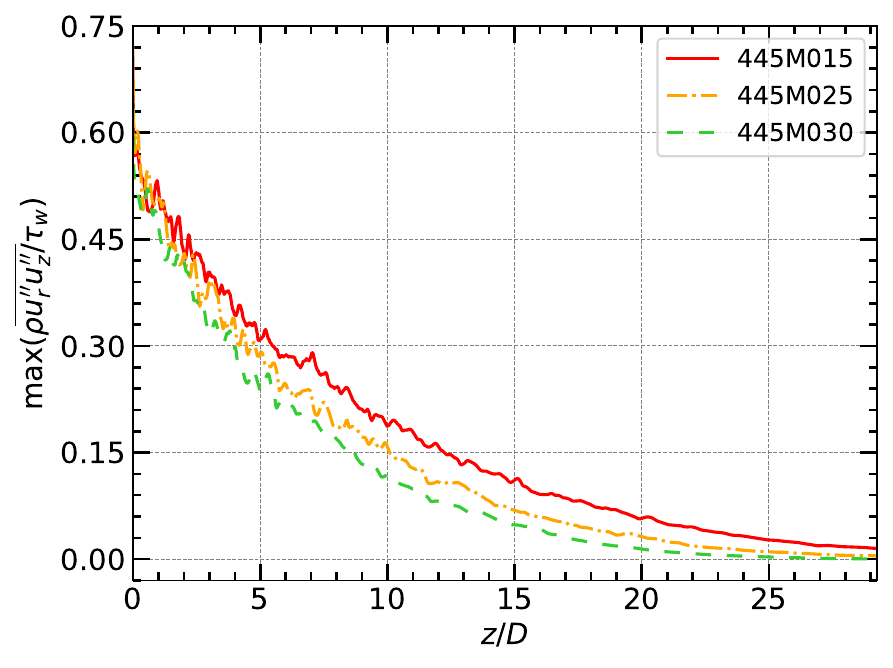}
  \end{minipage}\hfill
  \begin{minipage}{0.48\columnwidth}
    \centering
    \includegraphics[width=\columnwidth]{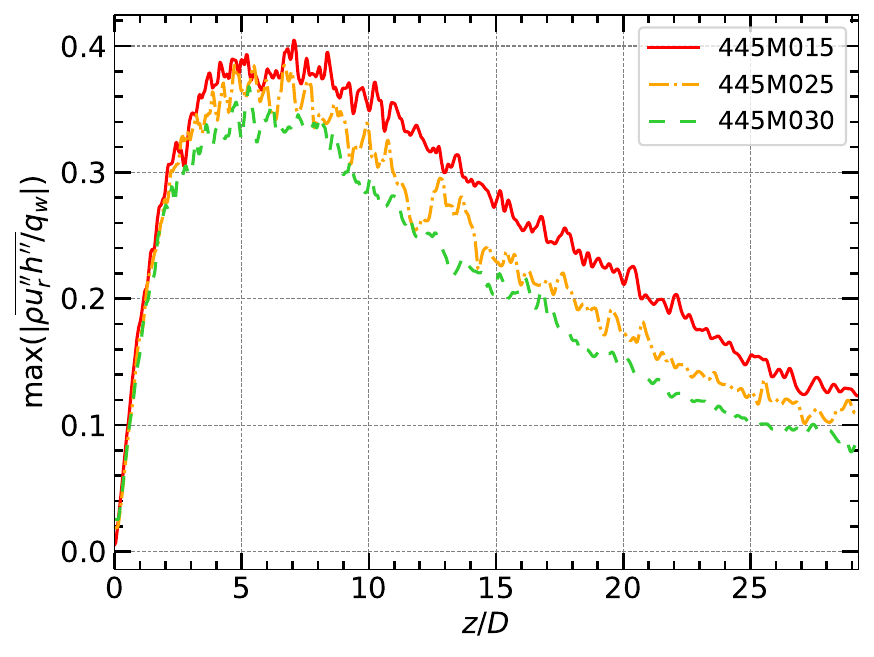}
  \end{minipage}
  \caption{Downstream evolution of the maxima of the turbulent shear stress (left) 
  and turbulent heat flux (absolute value, right) for cases 445M015 (solid red lines),
  445M025 (orange dash-dot lines), and 445M030 (green dashed lines).}
  \label{figStressMaxComp}
\end{figure}

This suppression also affects the turbulent transport of heat from the wall to the fluid,
quantified using the radial component of the turbulent heat flux $-\overline{\rho u_r^{\prime \prime} h^{\prime \prime}}$
shown in Fig.~\ref{figTurbHeatFluxComp}, where $h = C_p T$ is the specific enthalpy. As expected, the turbulent heat flux is small at $z/D = 0$
due to the onset of heating, and it grows rapidly to peak at around $z/D \approx 5$, followed by a monotonic decay with a similar Mach number trend
as the Reynolds stress components.  
For comparison, we plot the downstream evolution of the maxima of the Reynolds shear stress and turbulent heat flux
in Fig.~\ref{figStressMaxComp}. For $0 < z/D \lesssim 5$, the maxima of both quantities are comparable across cases,
with the turbulent heat flux rising and shear stress decaying from the onset of heating. This behavior is consistent with comparable
values of $K_v$ across cases in this section of the pipe (Fig.~\ref{figKvComp}). For $z/D \gtrsim 5$, the decay
in both quantities becomes more pronounced with increasing Mach number.  

\subsubsection{Instantaneous flow features}
\begin{figure}[pos=htbp]
	\centering
	\includegraphics[width=\columnwidth]{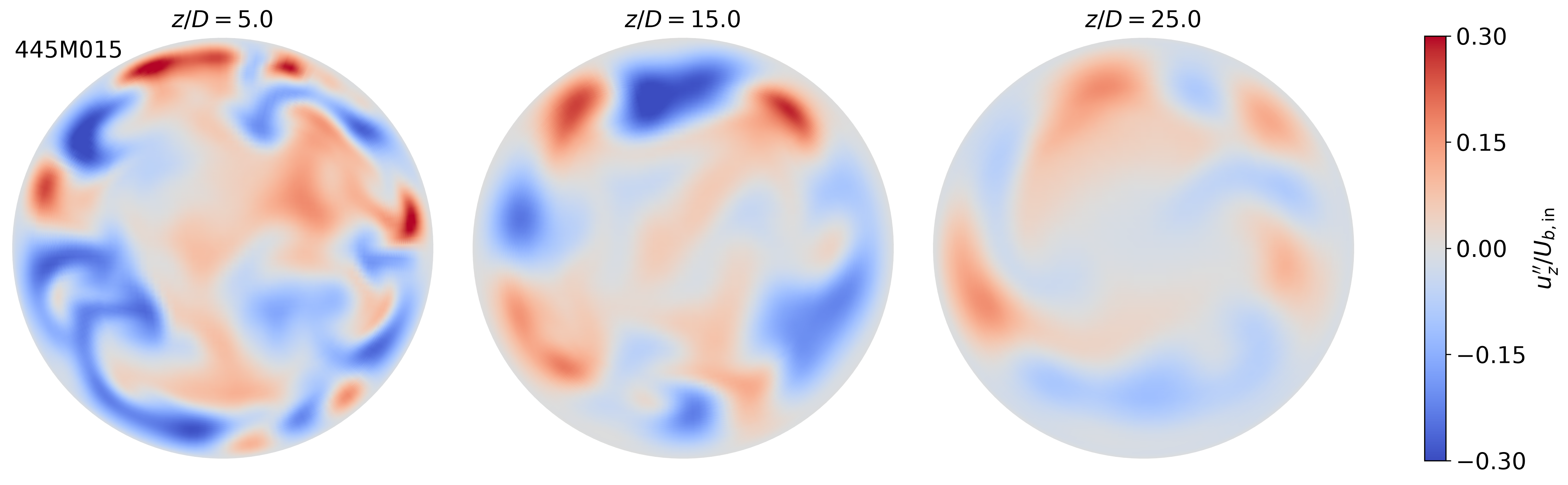}
  \rule{\columnwidth}{1pt}\\[4pt]
	\includegraphics[width=\columnwidth]{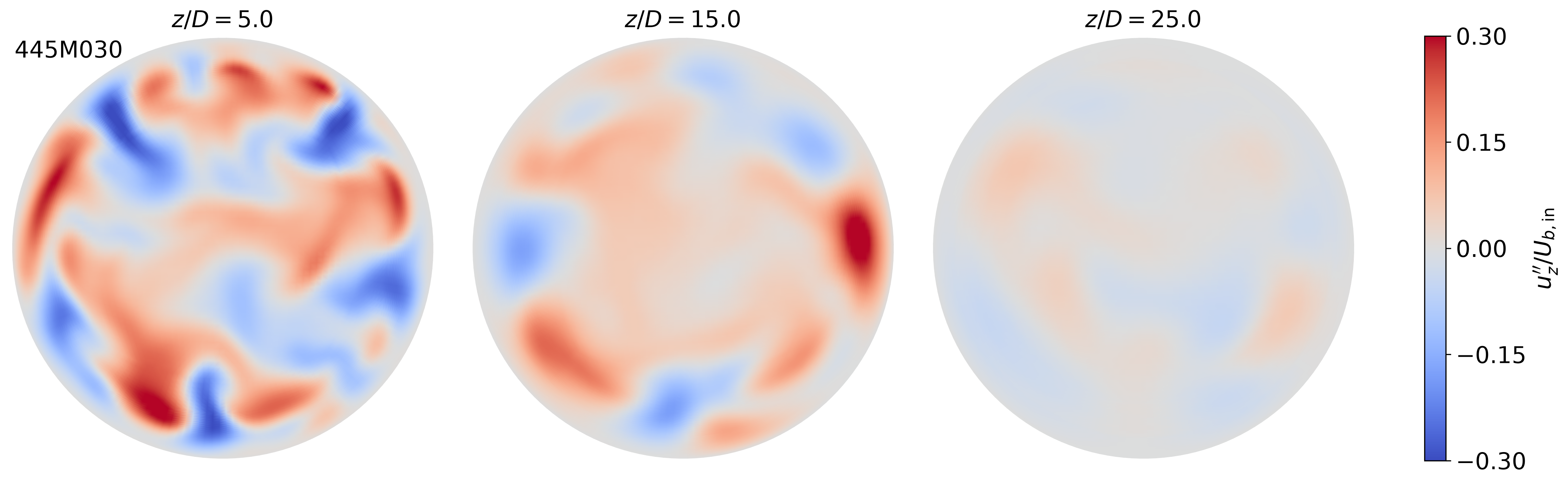}
	\caption{Two-dimensional slices of streamwise velocity fluctuations about 
  their local Favre-averaged mean values at three downstream locations $z/D = 5, 15,$ and $25$
  for cases 445M015 (top row) 445M030 (bottom row). Both rows use the same color range.}
	\label{figwSlices}
\end{figure}

\begin{figure}[pos=htbp]
	\centering
	\includegraphics[width=\columnwidth]{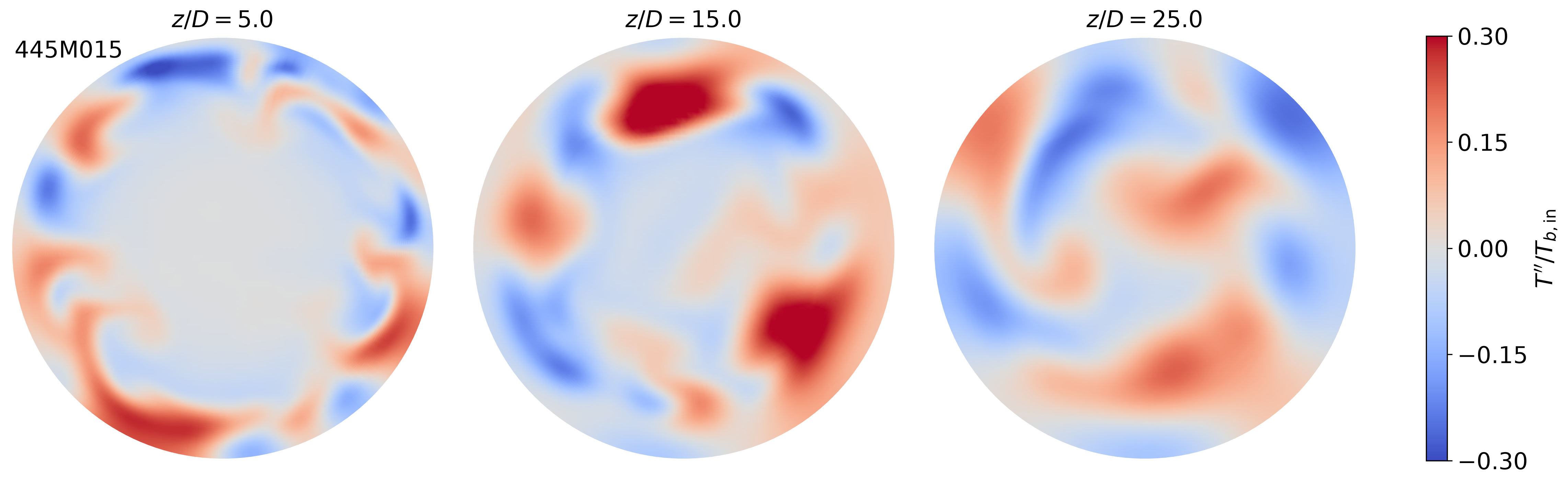}
  \rule{\columnwidth}{1pt}\\[4pt]
	\includegraphics[width=\columnwidth]{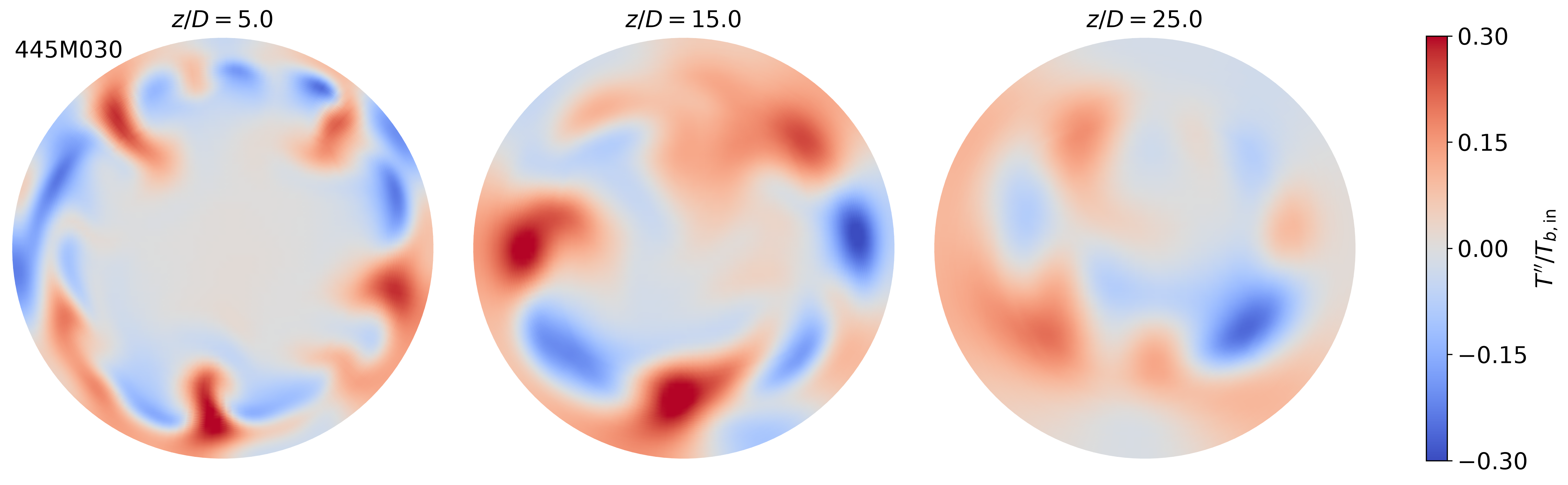}
	\caption{Two-dimensional slices of temperature fluctuations about 
  their local Favre-averaged mean values at three downstream locations $z/D = 5, 15,$ and $25$
  for cases 445M015 (top row) 445M030 (bottom row). Both rows use the same color range.}
	\label{figtSlices}
\end{figure}

To support the inferences drawn from the computed flow statistics above, we now examine
instantaneous flow features. Figs.~\ref{figwSlices} and~\ref{figtSlices} show instantaneous
slices of $u_z^{\prime \prime}/U_{b,\mathrm{in}}$ and $T^{\prime \prime}/T_{b,\mathrm{in}}$ for cases
445M015 and 445M030 at $z/D = 5, 15$ and $25$, with all slices extracted at the same time instance for both cases. 
Overall, the qualitative features of the flow structures are consistent with the evolution of the turbulent shear 
stress and heat flux maxima shown in Fig.~\ref{figStressMaxComp}.
At $z/D = 5$ (where the turbulent heat flux approximately peaks), $T^{\prime \prime}$ is confined to the near-wall 
region and the core is nearly unperturbed, as expected soon after the onset of heating at $z/D = 0$. In contrast, $u_z^{\prime \prime}$ 
is substantial across the entire cross-section since the flow entering the heated section is already turbulent.  Further downstream, 
$T^{\prime \prime}$ diffuses into the core, and the amplitude of both fluctuations decay monotonically. Similar to earlier observations, 
these results also show that the decay in $u_z^{\prime \prime}$ is stronger relative to $T^{\prime \prime}$ and the trend is more pronounced for case 445M030, 
where velocity fluctuations become negligible at $z/D = 25$, while temperature fluctuations remain visible.

\begin{figure}[pos=htbp]
	\centering
	\includegraphics[width=0.7\columnwidth]{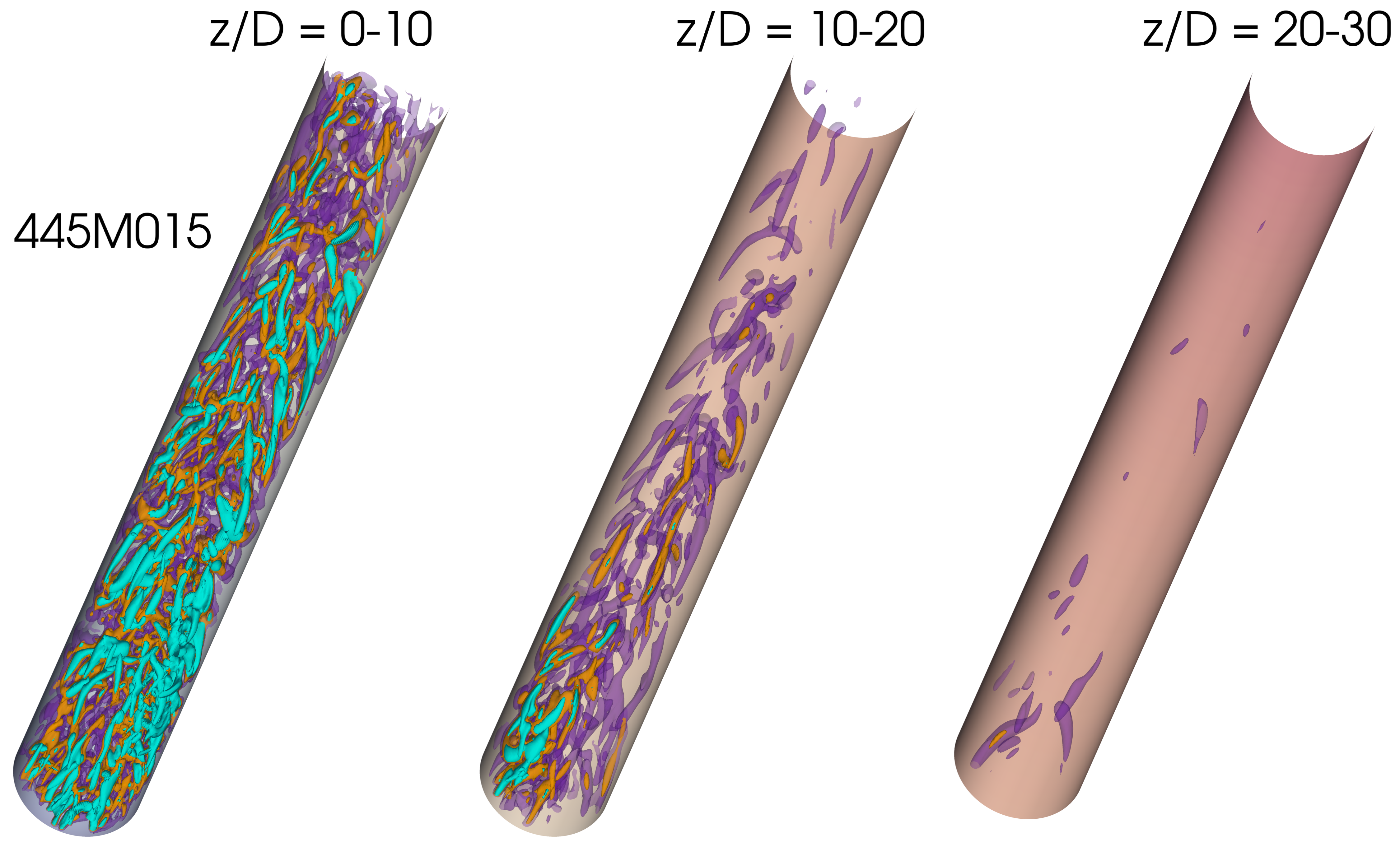}
	\caption{Isosurfaces of $Q$-criterion for case 445M015, with the heated section split into three equal parts.
  The isosurface levels are $QD^2/U_{b,\mathrm{in}}^2 = 0.35$ (purple), $1.5$ (orange), and $3$ (cyan). The purple and
  orange surfaces are lightly shaded for presentation clarity and the pipe wall surface is colored by mean wall temperature.}
	\label{figQcrit015}
\end{figure}

\begin{figure}[pos=htbp]
	\centering
	\includegraphics[width=0.7\columnwidth]{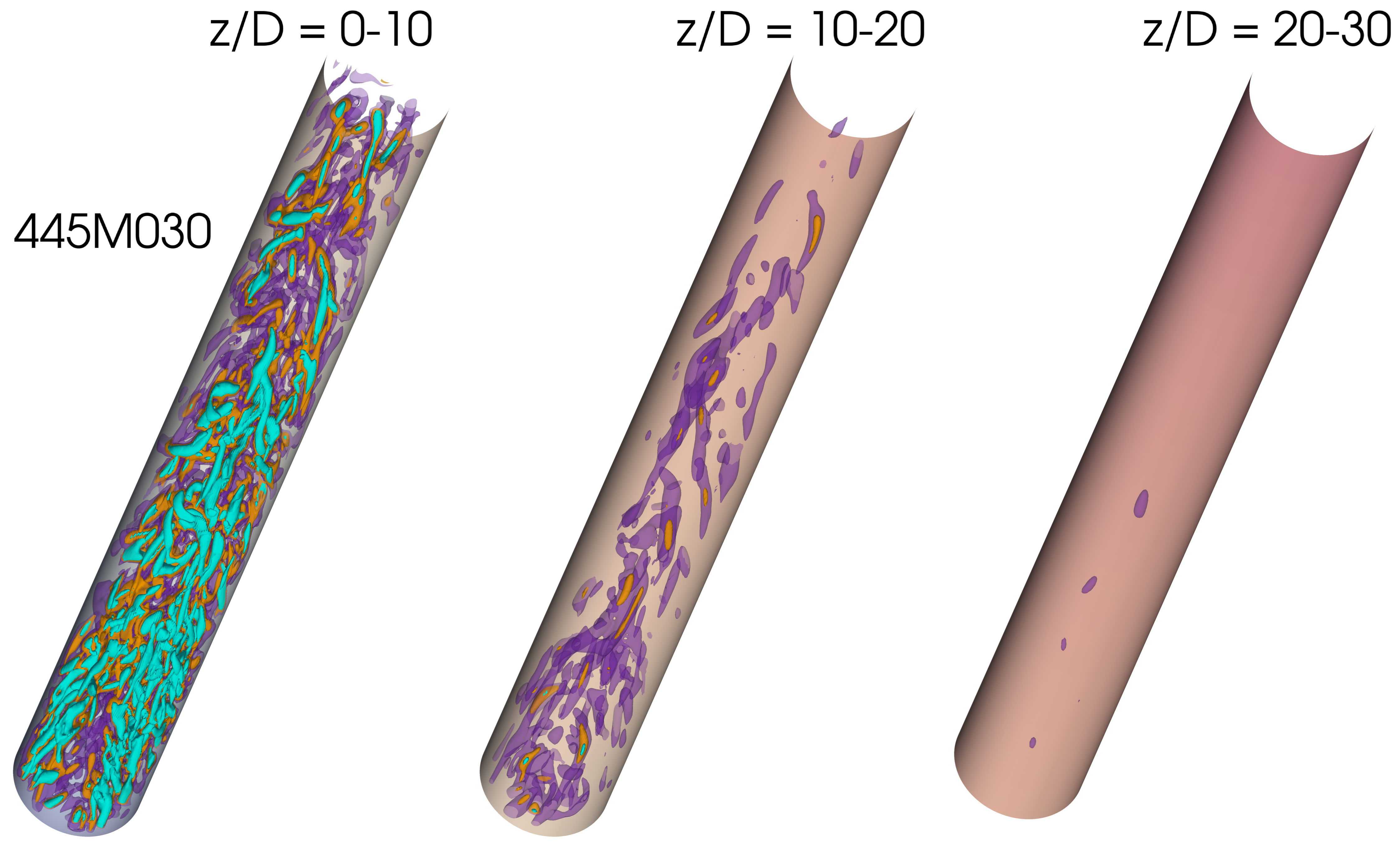}
	\caption{Isosurfaces of $Q$-criterion for case 445M030, with the heated section split into three equal parts.
  The isosurface levels are $QD^2/U_{b,\mathrm{in}}^2 = 0.35$ (purple), $1.5$ (orange), and $3$ (cyan). The purple and
  orange surfaces are lightly shaded for presentation clarity and the pipe wall surface is colored by mean wall temperature.}
	\label{figQcrit030}
\end{figure}

We visualize this decay in turbulence further by comparing the isosurfaces of the $Q$-criterion for cases 445M015 and 445M030 shown in Figs.~\ref{figQcrit015} and~\ref{figQcrit030}, respectively.
Here, the heated pipe length of $30D$ is split into three equal sections and the isosurface levels are identical for both cases, with $QD^2/U_{b,\mathrm{in}}^2 = 0.35, 1.5$, and $3$ shown in purple, orange, and 
cyan colors, respectively. Since $Q$ is typically largest near the wall due to large velocity gradients, the cyan-colored surfaces are more representative of the near-wall structures and the 
violet-colored structures are more populated in the core, with orange-colored structures in between. With the onset of heating, the near-wall structures appear to degrade first by $z/D \approx 10$--$12$
for both cases. This degradation is expected since the variation in fluid properties and local flow acceleration effects contributing to laminarization are strongest close to the wall. 
Similar to previous observations, these structures degrade earlier downstream for the higher Mach number case 445M030.
The structures in the core of the pipe survive farther downstream, with a similar trend of earlier decay for 445M030, where almost no structures remain for $z/D \gtrsim 20$.
Whereas, case 445M015 retains several weak elongated structures around $z/D \approx 20$ that eventually decay further downstream. These visualizations clearly show that the near-wall coherent structures of both velocity and temperature become coarser farther downstream, as expected by the variations of the flow statistics.

\section{Conclusions}
We performed DNS of compressible turbulent gaseous pipe flows with constant wall heat flux to investigate heat-induced laminarization. Previous studies considered the effect of Reynolds numbers and wall heat flux in the low-Mach limit. To assess the effects of Mach number on laminarization, we solved the fully compressible N-S equations. We first verified and validated our DNS framework against the measurements of laminarizing pipe flows in the low-Mach regime reported by \citet{Shehata_IJHMT_1998}, with the inlet $Re_b$ of 6000 and 4300. Our RANS simulations significantly underestimated the wall temperature for these cases.
To address the compressibility effects, we performed additional DNS runs with $M_{b,\mathrm{in}}$ of 0.25 and 0.3, with fixed $Re_b$ at 4300. The increase in Mach number resulted in larger streamwise acceleration in the heated section to promote laminarization. However, $c_f$ increased downstream due to compressibility. The Trettel-Larsson transform for velocity profiles was found to better capture the compressibility effects than the previous transformation that does not sufficiently account for variable properties of gases in the heated section. The transformed profile for the low-Mach case shifts above the log-law as the flow laminarizes, to approach the Poiseuille profile. In contrast, for the high-Mach cases, the profile shifts downward to be flattened and eventually peaks near the wall rather than the pipe center at downstream locations. This near-wall peaking is explained by the strong favorable pressure gradient, which acts as a pseudo-buoyancy, resulting from the streamwise acceleration enhanced in the compressible regime. Consequently, the temperature gradient increases in the core region as a result of the weakening of turbulent thermal transport. These results indicate that compressibility effects alter the laminarized state, which differs significantly from that of the low-Mach limit. The turbulent stresses, heat flux, and instantaneous flow visualizations together show that turbulence decay is stronger at higher Mach number, consistent with the larger streamwise acceleration.
Future studies could address other thermal boundary conditions such as heated isothermal walls and conjugate heat transfer that better represent application systems. 

\section*{Acknowledgments}
VK acknowledges the Apollo 11 Postdoctoral Fellowship through Purdue University. This work is supported by SRB. Co. Inc. and AFOSR. This work used the Delta GPU cluster at the National Center for Supercomputing Applications (NCSA) through allocation PHY250084 from the Advanced Cyberinfrastructure Coordination Ecosystem: Services \& Support (ACCESS) program~\citep{ACCESS_citation}, which is supported by National Science Foundation grants \#2138259, \#2138286, \#2138307, \#2137603, and \#2138296.
We thank Dr. Thibault Maurel-Oujia for his initial assistance with the mesh generation.

\appendix
\section{Definition of the near-outlet sponge layer}\label{spongeLayerDef}
We damp the fluctuations inside the sponge layer by relaxing the conservative variables
$\phi=(\rho,\rho u_i,\rho E)$ towards a target state $\phi_\mathrm{target}$ by adding the following source term to the right-hand-side
of Eqn.~\eqref{govEq}
\begin{equation}
  S_\phi = -\sigma(z)(\phi - \phi_\mathrm{target}), 
\end{equation}
with the sponge strength parameter $\sigma(z)$ defined as
\begin{equation}
  \sigma(z) = \sigma_0 \chi^2, \quad \chi = \max\left[0,\min\left(\dfrac{z-z_s}{L_s},1\right)\right].
\end{equation}
Here, we set $\sigma_0 = 5$ based on prior testing and $z_s = 30D, L_s = 10D$ follow from the problem setup discussed in Section~\ref{secMethod}.
We compute $\phi_\mathrm{target}$ from the azimuthal average of the conserved variables at each Runge-Kutta substep as
\begin{equation}
\begin{aligned}
  \rho_\mathrm{target} &= \langle\rho\rangle_\theta, \\
  (\rho u_i)_\mathrm{target} &= \langle\rho u_i\rangle_\theta, \\
  (\rho E)_\mathrm{target} &= \dfrac{p_\mathrm{out}}{\gamma - 1} + \dfrac{1}{2}\,\dfrac{\left(\langle \rho u_i \rangle_\theta\right)^2}{\langle \rho \rangle_\theta}.
\end{aligned}
\end{equation}
Since $\phi_\mathrm{target}$ for $\rho$ and $\rho u_i$ are azimuthal means, the source term damps azimuthal fluctuations without
altering the mean mass and momentum, whereas the target for $\rho E$ drives the mean pressure towards the outlet pressure $p_\mathrm{out}$.
In addition, the viscosity and thermal conductivity are artificially increased within the sponge layer as $\mu_s = \mu(1+\chi^2)$ and
$\kappa_s = \kappa(1+\chi^2)$ to further damp the small scales. Finally, we use an adiabatic slip wall in the sponge layer
by setting $\mu_{s,w} = \kappa_{s,w} = 0$ at the wall to minimize the pressure drop.


\printcredits

\bibliographystyle{unsrtnat}

\bibliography{references}

@book{HTGR_OECD,
  title={High-temperature gas-cooled reactors and industrial heat applications},
  author={Organisation for Economic Co-operation and Development},
  year={2022},
  publisher={OECD Publishing}
}

@techreport{FortVrain_2004,
  title={Fort Saint Vrain gas cooled reactor operational experience},
  author={Copinger, DA and Moses, DL and Cupidon, LR},
  year={2004},
  institution={Nuclear Regulatory Commission, Washington, DC (United States). Div. of~…}
}

@conference{HTTR_Japan,
  author       = {Baba, O and Kunitomi, K and Kawaji, S and Tanaka, T and Shiozawa, S and Okubo, M},
  title        = {Design and present status of high-temperature engineering test reactor},
  url          = {https://www.osti.gov/biblio/248164},
  place        = {United States},
  organization = {},
  publisher    = {American Society of Mechanical Engineers, New York, NY (United States)},
  year         = {1996},
  month        = {07}}

@article{McEligot_IJHMT_1970,
title = {Relaminarization in tubes},
journal = {International Journal of Heat and Mass Transfer},
volume = {13},
number = {2},
pages = {431-433},
year = {1970},
issn = {0017-9310},
doi = {https://doi.org/10.1016/0017-9310(70)90118-3},
author = {D.M. McEligot and C.W. Coon and H.C. Perkins}
}

@article{Perkins_JHT_1975,
    author = {Perkins, K.R. and McEligot, D. M.},
    title = {Mean Temperature Profiles in Heated Laminarizing Air Flows},
    journal = {Journal of Heat Transfer},
    volume = {97},
    number = {4},
    pages = {589-593},
    year = {1975},
    month = {11},
    issn = {0022-1481},
    doi = {10.1115/1.3450435}
}

@article{Satake_IJHMT_2000,
  title={Direct numerical simulation for laminarization of turbulent forced gas flows in circular tubes with strong heating},
  author={Satake, S and Kunugi, T and Shehata, A.M. and McEligot, D.M.},
  journal={International Journal of Heat and Fluid Flow},
  volume={21},
  number={5},
  pages={526--534},
  year={2000},
  publisher={Elsevier}
}

@article{Valentin_JHT_2017,
  title={Experimental investigation of convection heat transfer in high pressure and high temperature gas flows},
  author={Valent{\'\i}n, F.I. and Anderson, R and Kawaji, M},
  journal={Journal of Heat Transfer},
  volume={139},
  number={9},
  pages={091704},
  year={2017},
  publisher={American Society of Mechanical Engineers}
}

@article{Valentin_JHT_2018_ForcedMixed,
  title={Forced and mixed convection heat transfer at high pressure and high temperature in a graphite flow channel},
  author={Valent{\'\i}n, F.I. and Artoun, N and Kawaji, M and McEligot, D.M.},
  journal={Journal of Heat Transfer},
  volume={140},
  number={12},
  pages={122502},
  year={2018},
  publisher={American Society of Mechanical Engineers}
}

@article{Valentin_JHT_2018_Lam,
  title={Experimental investigation of flow laminarization in a graphite flow channel at high pressure and high temperature},
  author={Valent{\'\i}n, F.I. and Artoun, N and Kawaji, M},
  journal={Journal of Heat Transfer},
  volume={140},
  number={11},
  pages={112004},
  year={2018},
  publisher={American Society of Mechanical Engineers}
}

@article{Mikie_IJHMT_2002,
title = {Temperature, velocity and mean turbulence structure in strongly heated internal gas flows: Comparison of numerical predictions with data},
journal = {International Journal of Heat and Mass Transfer},
volume = {45},
number = {21},
pages = {4333-4352},
year = {2002},
issn = {0017-9310},
doi = {https://doi.org/10.1016/S0017-9310(02)00119-9},
author = {D.P. Mikielewicz and A.M. Shehata and J.D. Jackson and D.M. McEligot}
}

@inproceedings{Franko_AIAACFD_2015,
  title={CFD for next generation hardware: Experiences with proxy applications},
  author={Franko, K and Fisher, T.C. and Lin, P and Bova, S.W.},
  booktitle={22nd AIAA Computational Fluid Dynamics Conference},
  pages={3053},
  year={2015}
}

@misc{miniAeroPearson,
  author       = {Pearson, C},
  title        = {miniAero {{CFD Mini-Application}}},
  howpublished = {\url{https://github.com/cwpearson/miniAero#miniaero-cfd-mini-application}},
  note         = {Accessed: December 5, 2026}
}

@techreport{Heroux_Sandia_2009,
  title       = {{Improving Performance via Mini-applications}},
  author      = {Heroux, M.A. and Doerfler, D.W. and Crozier, P.S.
                 and Willenbring, J.M. and Edwards, H.C. and Williams, A
                 and Rajan, M and Keiter, E.R. and Thornquist, H.K.
                 and Numrich, R.W.},
  institution = {Sandia National Laboratories},
  number      = {SAND2009-5574},
  year        = {2009}
}

@article{Edwards_JPDC_2014,
  title={Kokkos: Enabling manycore performance portability through polymorphic memory access patterns},
  author={Edwards, H.C. and Trott, C.R. and Sunderland, D},
  journal={Journal of Parallel and Distributed Computing},
  volume={74},
  number={12},
  pages={3202--3216},
  year={2014},
  publisher={Elsevier}
}

@article{Modesti_CF_2017,
  title={A low-dissipative solver for turbulent compressible flows on unstructured meshes, with OpenFOAM implementation},
  author={Modesti, D and Pirozzoli, S},
  journal={Computers \& Fluids},
  volume={152},
  pages={14--23},
  year={2017},
  publisher={Elsevier}
}

@article{Haselbacher_AIAA_2000,
author = {Haselbacher, A and Blazek, J},
title = {Accurate and Efficient Discretization of Navier-Stokes Equations on Mixed Grids},
journal = {AIAA Journal},
volume = {38},
number = {11},
pages = {2094-2102},
year = {2000},
doi = {10.2514/2.871},
}

@article{Yao_JFM_2023, 
title={Direct numerical simulations of turbulent pipe flow up to $Re_\tau \approx 5200$}, 
volume={956}, 
DOI={10.1017/jfm.2022.1013}, 
journal={Journal of Fluid Mechanics}, 
author={Yao, J and Rezaeiravesh, S and Schlatter, P and Hussain, F}, 
year={2023}, pages={A18}
}

@article{Xie_FTC_2008,
  title={Efficient generation of inflow conditions for large eddy simulation of street-scale flows},
  author={Xie, Z.-T. and Castro, I.P.},
  journal={Flow, Turbulence and Combustion},
  volume={81},
  number={3},
  pages={449--470},
  year={2008},
  publisher={Springer}
}

@techreport{Shehata_Report_1995,
  title={Turbulence structure in the viscous layer of strongly heated gas flows},
  author={Shehata, A.M. and McEligot, D.M.},
  year={1995},
  institution={Lockheed Idaho Technologies Co., Idaho Falls, ID (United States)}
}

@article{Shehata_IJHMT_1998,
  title={Mean structure in the viscous layer of strongly-heated internal gas flows. Measurements},
  author={Shehata, A.M. and McEligot, D.M.},
  journal={International Journal of Heat and Mass Transfer},
  volume={41},
  number={24},
  pages={4297--4313},
  year={1998},
  publisher={Elsevier}
}

@article{Bae_PoF_2006,
  title={Effects of large density variation on strongly heated internal air flows},
  author={Bae, J.H. and Yoo, J.Y. and Choi, H and McEligot, D.M.},
  journal={Physics of Fluids},
  volume={18},
  number={7},
  year={2006},
  publisher={AIP Publishing}
}

@article{Chu_IJHMT_2016,
  title={Direct numerical simulation of strongly heated air flow in a vertical pipe},
  author={Chu, X and Laurien, E and McEligot, D.M.},
  journal={International Journal of Heat and Mass Transfer},
  volume={101},
  pages={1163--1176},
  year={2016},
  publisher={Elsevier}
}

@article{Geuzaine_Gmsh_2009,
  title={Gmsh: a three-dimensional finite element mesh generator},
  author={Geuzaine, C and Remacle, J.-F. and Dular, P},
  journal={International Journal for Numerical Methods in Engineering},
  volume={79},
  number={11},
  pages={1309--1331},
  year={2009}
}

@misc{pipeMeshKTH,
  author       = {{S Rezaeiravesh}},
  title        = {{PipeMesh}: gmsh script for generating {2D}/{3D} mesh for straight pipe},
  howpublished = {\url{https://github.com/KTH-Nek5000/PipeMesh}},
  note         = {GitHub repository. Accessed: 2026-11-05},
  year         = {2026}
}

@article{Pirozzoli_JFM_2021, 
title={One-point statistics for turbulent pipe flow up to ${\textit {Re}}_{\tau } \approx 6000$}, 
volume={926}, DOI={10.1017/jfm.2021.727}, 
journal={Journal of Fluid Mechanics}, 
author={Pirozzoli, S and Romero, J and Fatica, M and Verzicco, R and Orlandi, P}, 
year={2021}, 
pages={A28}
}

@book{Shapiro_Book_1953,
  title={The dynamics and thermodynamics of compressible fluid flow (Vol. 1)},
  author={Shapiro, A.H.},
  journal={New York: Ronald Press},
  year={1953}
}

@article{Piomelli_PoF_2013,
  title={Numerical simulations of spatially developing, accelerating boundary layers},
  author={Piomelli, U and Yuan, J},
  journal={Physics of Fluids},
  volume={25},
  number={10},
  year={2013},
  publisher={AIP Publishing}
}

@article{McEligot_NED_2004,
  title={“Deterioration” criteria for convective heat transfer in gas flow through non-circular ducts},
  author={McEligot, D.M. and Jackson, J.D.},
  journal={Nuclear Engineering and Design},
  volume={232},
  number={3},
  pages={327--333},
  year={2004},
  publisher={Elsevier}
}

@article{Hasan_PRF_2023,
  title={Incorporating intrinsic compressibility effects in velocity transformations for wall-bounded turbulent flows},
  author={Hasan, A.M. and Larsson, J and Pirozzoli, S and Pecnik, R},
  journal={Physical Review Fluids},
  volume={8},
  number={11},
  pages={L112601},
  year={2023},
  publisher={APS}
}

@article{Patel_JFM_2016,
  title={The influence of near-wall density and viscosity gradients on turbulence in channel flows},
  author={Patel, A and Boersma, B.J. and Pecnik, R},
  journal={Journal of Fluid Mechanics},
  volume={809},
  pages={793--820},
  year={2016},
  publisher={Cambridge University Press}
}

@article{Griffin_PNAS_2021,
  title={Velocity transformation for compressible wall-bounded turbulent flows with and without heat transfer},
  author={Griffin, K.P. and Fu, L and Moin, P},
  journal={Proceedings of the National Academy of Sciences},
  volume={118},
  number={34},
  pages={e2111144118},
  year={2021},
  publisher={National Academy of Sciences}
}

@article{VanDriest_JAS_1951,
  title={Turbulent boundary layer in compressible fluids},
  author={Van Driest, E.R.},
  journal={Journal of the Aeronautical Sciences},
  volume={18},
  number={3},
  pages={145--160},
  year={1951}
}

@phdthesis{Danberg_Thesis_1964,
  title  = {Characteristics of the turbulent boundary layer with heat and mass transfer at {M} = 6.7},
  author = {Danberg, J.E.},
  school = {Catholic University of America, Washington D.C.},
  year   = {1964},
  type   = {{Ph.D.} dissertation}
}

@article{Trettel_PoF_2016,
  title={Mean velocity scaling for compressible wall turbulence with heat transfer},
  author={Trettel, A and Larsson, J},
  journal={Physics of Fluids},
  volume={28},
  number={2},
  year={2016},
  publisher={AIP Publishing}
}

@inproceedings{ACCESS_citation, 
author = {Boerner, T.J. and Deems, S and Furlani, T.R. and Knuth, S.L. and Towns, J}, 
title = {ACCESS: Advancing Innovation: {{NSF}}’s Advanced Cyberinfrastructure Coordination Ecosystem: Services \& Support}, 
year = {2023}, 
isbn = {9781450399852}, 
publisher = {Association for Computing Machinery}, 
address = {New York, NY, USA}, 
doi = {10.1145/3569951.3597559}, 
booktitle = {Practice and Experience in Advanced Research Computing 2023: Computing for the Common Good}, 
pages = {173–176}, 
numpages = {4}, 
location = {Portland, OR, USA}, 
series = {PEARC '23} 
}

@article{Gottlieb_Shu_SSPRK3,
  title={Total variation diminishing Runge-Kutta schemes},
  author={Gottlieb, S and Shu, C.-W.},
  journal={Mathematics of Computation},
  volume={67},
  number={221},
  pages={73--85},
  year={1998}
}

@article{Asako_IJHMT_2005,
  title={Effect of compressibility on gaseous flows in a micro-tube},
  author={Asako, Y and Nakayama, K and Shinozuka, Te},
  journal={International Journal of Heat and Mass Transfer},
  volume={48},
  number={23-24},
  pages={4985--4994},
  year={2005},
  publisher={Elsevier}
}

@article{Menter_RANS,
  author = {Menter, F.R.},
  title = {Two-equation eddy-viscosity turbulence models for engineering applications},
  journal = {AIAA Journal},
  volume = {32},
  number = {8},
  pages = {1598-1605},
  year = {1994},
  doi = {10.2514/3.12149},
}

@article{He_JFM_2021, 
  title={Turbulence in a heated pipe at supercritical pressure}, 
  volume={920}, DOI={10.1017/jfm.2021.458}, 
  journal={Journal of Fluid Mechanics}, 
  author={He, J. and Tian, R. and Jiang, P.X. and He, S.}, 
  year={2021}, 
  pages={A45}
}

@article{Chu_JFM_2024, 
  title={The minimal seed for transition to convective turbulence in heated pipe flow}, 
  volume={997}, 
  DOI={10.1017/jfm.2024.589}, 
  journal={Journal of Fluid Mechanics}, 
  author={Chu, S and Willis, A.P. and Marensi, E}, 
  year={2024}, 
  pages={A46}
}

@article{moin1998direct,
  title={Direct numerical simulation: a tool in turbulence research},
  author={Moin, P and Mahesh, K},
  journal={Annual Review of Fluid Mechanics},
  volume={30},
  number={1},
  pages={539--578},
  year={1998},
  publisher={Annual Reviews, 4139 El Camino Way, PO Box 10139, Palo Alto, CA 94303-0139, USA}
}

\end{document}